\documentclass[11pt,a4paper]{article}
\usepackage[T1]{fontenc}
\usepackage[utf8]{inputenc}
\usepackage{lmodern}
\usepackage[english]{babel}
\usepackage[a4paper,margin=2.6cm]{geometry}
\usepackage{amsmath,amssymb}
\usepackage{graphicx}
\usepackage{xcolor}
\usepackage{caption}
\usepackage{booktabs}
\usepackage{array}
\usepackage{placeins}
\usepackage{longtable}
\usepackage[hidelinks]{hyperref}
\hypersetup{pdftitle={Light and living matter},pdfauthor={Giancarlo Reali},
  pdfsubject={Tissue optics and laser-tissue interaction, seen with oscillating dipoles},
  pdfkeywords={tissue optics, scattering, chromophores, laser-tissue interaction, photothermal, photodisruption}}

\newif\ifmarked \markedfalse
\newcommand{\rev}[1]{\ifmarked{\color{red}#1}\color{black}{}\else#1\fi}
\newcommand{\revon}{\ifmarked\color{red}\fi}

\graphicspath{{fig/}}
\newcommand{\ud}{\mathrm{d}}

\definecolor{shadecolor}{RGB}{238,242,248}
\usepackage[breakable,skins]{tcolorbox}
\newtcolorbox{panelbox}{breakable,enhanced,colback=shadecolor,colframe=shadecolor,boxrule=0pt,
  arc=0pt,left=6pt,right=6pt,top=6pt,bottom=6pt,before skip=10pt,after skip=10pt,fontupper=\small}
\newenvironment{panel}[1]{\begin{panelbox}\noindent\textbf{#1}\par\smallskip\noindent\ignorespaces}%
  {\end{panelbox}}

\newcommand{\LM}[1]{Sec.~#1 of Ref.~\cite{LM}}
\newcommand{\LMs}[2]{Secs.~#1 and~#2 of Ref.~\cite{LM}}

\title{\textbf{Light and living matter}\\[0.4em]
\large From the optics of tissue to laser surgery\\[0.2em]
\normalsize A companion to \emph{How light interacts with matter, revisited}}
\author{Giancarlo Reali\\[0.3em]
\small \rev{Bright Solutions S.r.l., Via degli Artigiani 27, 27010 Cura Carpignano (PV), Italy}\\
\small \rev{\texttt{g.reali@brightsolutions.it} \quad -- \quad ORCID 0000-0001-9943-5079}}
\date{\small \rev{December 2026}}

\begin{document}
\maketitle

\begin{abstract}
\noindent The companion essay~\cite{LM} told how light interacts with transparent matter in the
language of oscillating dipoles and retarded fields. Living tissue is a harder case: it is
disordered on every scale from nanometres to millimetres, it contains strongly absorbing molecules,
and it reacts to the energy it absorbs---it warms, changes chemically, breaks. This text follows
light into tissue with the same tools. Disorder turns the sideways scattering that cancels in glass
into the dominant process, and order on a scale smaller than the wavelength explains why cornea and
lens are transparent. The chromophores---hemoglobin, melanin, water, the proteins and the
nucleic acids---are oscillators with broad bands; their spectra, together with scattering, fix how
deep light of each colour penetrates and open the ``optical window'' of the red and near infrared.
Laser light
adds two controls that sunlight lacks, time and intensity, and with them the classical map of
laser--tissue interactions: photochemical, photothermal, photoablative, photomechanical and
plasma-mediated, each reduced to a comparison between a few lengths and times computed from
published optical data.
\rev{The two-temperature model follows the absorbed energy from the coherent motion of the electrons to
their heat and to that of the lattice. Ultrashort pulses end before the energy thermalizes, and before
the free electrons reach the critical density or the plume can shield the target: this is why they cut
with little heat. In a tissue, multiple
scattering spreads the light in space and stretches it in time, and the heat left behind diffuses in
three dimensions; a short pulse confines it in a buried target, a long one spreads it around. The main medical applications are then reviewed, from dermatology and tattoo removal
to refractive surgery, urology, oncology and optical diagnostics.}
\rev{A short section turns the story around: in the light organ of a small squid, light is made by
bacteria that switch it on only when they are many, and shaped by tissue that acts as reflector,
lens, filter and shutter.}
\end{abstract}

\begin{center}
\includegraphics[width=0.45\textwidth]{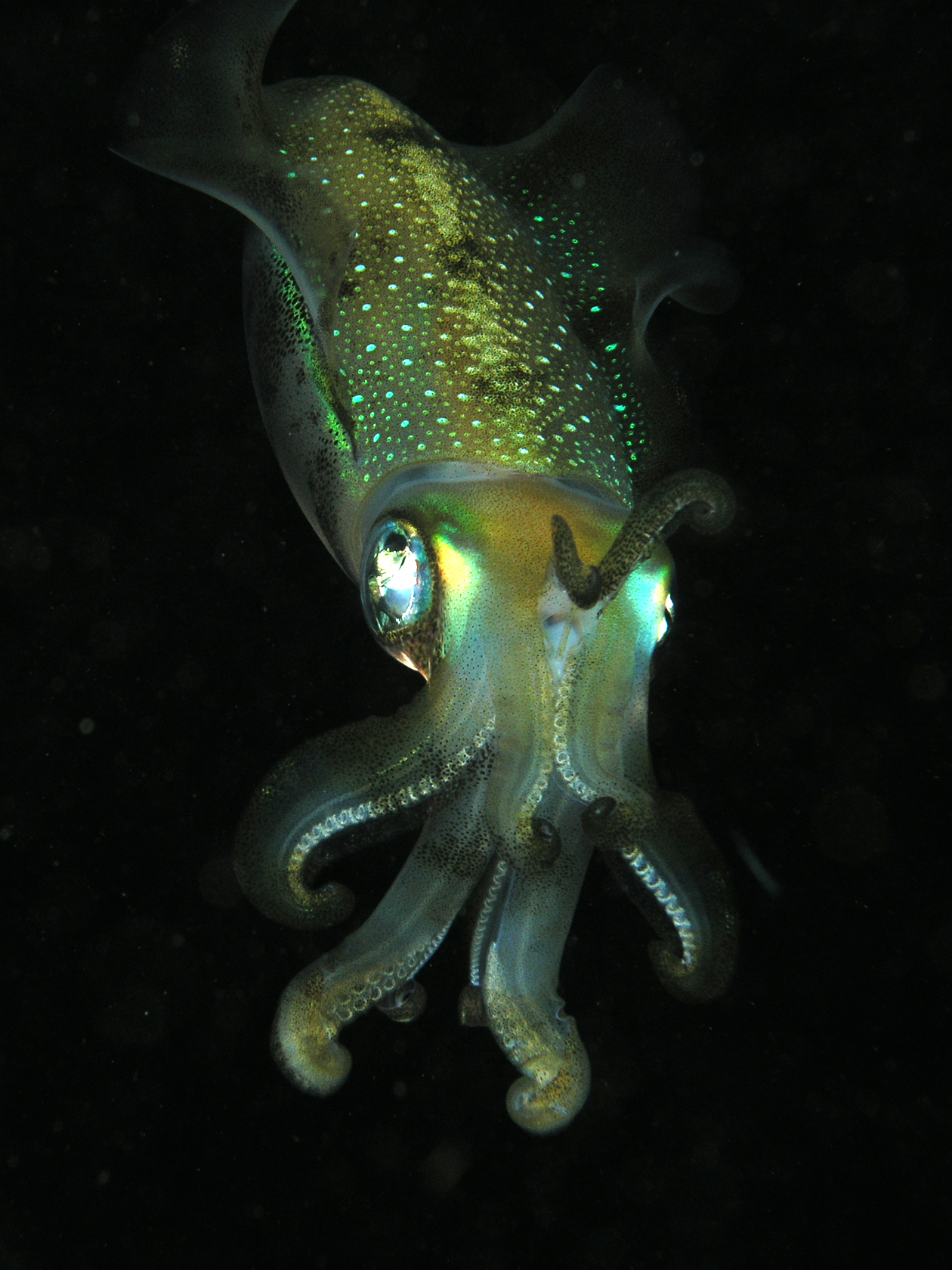}
\captionof{figure}{\rev{A reef squid at night, lit by the photographer's flash (Komodo National Park,
probably \emph{Sepioteuthis lessoniana}). The green and blue spots are not bioluminescence: they are
the flash returned by iridophores, cells holding stacks of thin platelets of the protein reflectin,
which act as multilayer mirrors. The same kind of mirror, behind a lamp of luminous bacteria, lets
the bobtail squid make its own light and erase its shadow against the moonlight
(Sec.~\ref{sec:squid}). Photo: Nhobgood, ``Squid komodo'' (2006), Wikimedia Commons, licensed under
CC BY-SA 3.0, \texttt{creativecommons.org/licenses/by-sa/3.0}.}}
\label{fig:opener}
\end{center}

{\small\setlength{\parskip}{0pt}\tableofcontents}

% ============================================================================
\section{Introduction: from glass to tissue}
\label{sec:intro}
% ============================================================================

In the companion essay~\cite{LM} every phenomenon was obtained from three ingredients: the
\emph{oscillator}, an electron bound by a spring, which responds to the field with an amplitude and a
phase; the \emph{sheet}, an ordered layer of oscillators whose wavelets add up only forward and
backward; and \emph{self-consistency}, the requirement that each oscillator be driven by the total
field, which gives the extinction of the incident wave and the refractive index. Glass, water and
air were the protagonists, and their most important property was transparency.

Living tissue is different in three ways, and this text is organized around them.
\begin{enumerate}
\item \emph{It is disordered.} Cells, nuclei, mitochondria, membranes and collagen fibres have
refractive indices between 1.35 and 1.6 and sizes from a few nanometres to tens of micrometres. The
sideways wavelets, which in an ordered medium cancel (\LM{2}), here survive: tissue is a
\emph{turbid} medium, and light in it is scattered many times before it is absorbed or comes out.
The exceptions, cornea and lens, are transparent because their disorder is of a special kind.
\item \emph{It contains chromophores}: molecules whose oscillators resonate in the ultraviolet,
visible or infrared, with strengths and widths far larger than those of the dilute gases of the
companion essay. Hemoglobin, melanin and water decide, together with scattering, where light of each
wavelength goes.
\item \emph{It responds.} The energy absorbed by a chromophore does not simply return as light: it
becomes heat, drives chemical reactions, and at high intensity breaks molecules and tissues. Here the
classical picture must be completed with the quantum one, as in the last sections of the companion
essay (\rev{\LMs{9}{10}}): what matters is often the energy of a single photon.
\end{enumerate}
\rev{Living matter can also make light: Sec.~\ref{sec:squid} follows the same ingredients in
reverse, in the light organ of a squid.}
Ordinary light, from the sun or a lamp, explores the first two points. A laser adds two controls that
nature does not offer: the \emph{time} over which the energy is delivered, from continuous to
femtoseconds, and the \emph{intensity}, up to values at which the response is no longer linear. The
second half of the text shows how these two controls, together with the wavelength, select one of a
few physical mechanisms, and how each mechanism is used in medicine.

Throughout, the numbers in the figures are computed from published optical data and simple models;
the scripts are listed at the end. The notation is that of Ref.~\cite{LM}.

% ============================================================================
\section{Tissue as an optical medium}
\label{sec:tissue}
% ============================================================================

% ----------------------------------------------------------------------------
\subsection{Reflection and refraction at the surface}
\label{sec:surface}
% ----------------------------------------------------------------------------

Light meeting the skin is first partly reflected at its surface, exactly as at a window
(\LM{5}). The outer layer of the skin, the stratum corneum, has an index of about 1.55, and the
regular, mirror-like reflection is 4--7\% of the incident light~\cite{AndersonParrish1981}. It is
the shine of a face or of wet skin, and it carries no information on what lies beneath: \rev{it has
the colour of the incident light, whatever the colour of the skin, like the reflection from glass}
(\LM{5}). Most of the light that comes back from the
skin comes from inside, after many scattering events, and it is coloured by what it met on its way.

Refraction matters most in the eye, whose transparent media form an image on the retina (\LM{7}).
The cornea, with index 1.376, provides about two thirds of the focusing power of the eye, because
its front surface separates air from tissue; the crystalline lens, whose index grows from about 1.39
at the edge to 1.41 at the centre, adds the rest and changes its shape to focus at different
distances~\cite{AtchisonSmith}. Under water, where the outer medium has nearly the index of the
cornea, its focusing power is almost lost, and we see blurred.

% ----------------------------------------------------------------------------
\subsection{Why tissue is turbid}
\label{sec:turbid}
% ----------------------------------------------------------------------------

In the companion essay the scattering of a collection of atoms was written as the scattering of a
single atom multiplied by the structure factor, $F(\mathbf q)=\sum_je^{i\mathbf q\cdot\mathbf r_j}$
(\LM{2})\rev{, where $\mathbf r_j$ are the positions of the scatterers and
$\mathbf q=\mathbf k_s-\mathbf k_i$ is the scattering vector, the difference between the wave vectors
of the scattered and incident waves; for a scattering angle $\theta$, $q=2k\sin(\theta/2)$, with
$k=2\pi n/\lambda$. The phase $\mathbf q\cdot\mathbf r_j$ is the extra path, in radians, of the
wavelet scattered by the $j$-th particle.} In the forward direction all the wavelets add in step and build, with the incident
wave, the refracted one; in any other direction they add with random phases if the scatterers are
placed at random, and the intensity is $N$ times that of one scatterer; in an ordered medium, with
spacing much smaller than the wavelength, they cancel, and there is no sideways light. Glass is
transparent because, on the scale of the wavelength, its molecules are densely and uniformly packed.

\begin{figure}[!htbp]
\centering
\includegraphics[width=\textwidth]{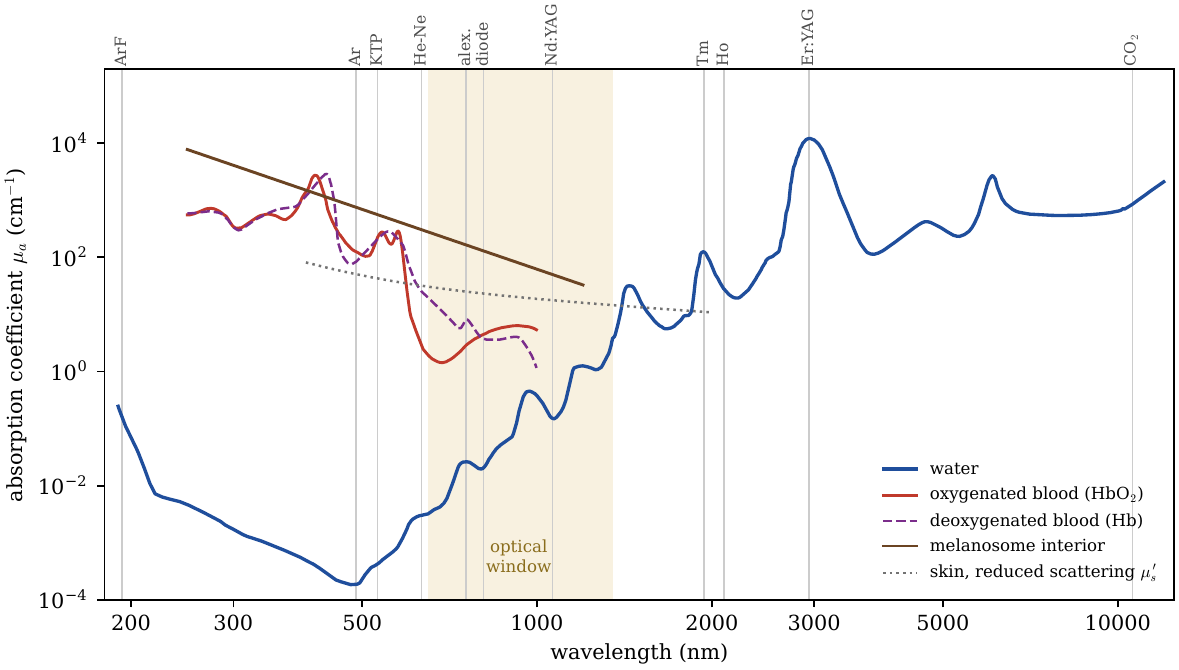}
\caption{Absorption coefficients of the main chromophores of tissue: water~\cite{Segelstein,HaleQuerry},
whole blood (150~g/L of hemoglobin) fully oxygenated and deoxygenated (molar extinction compiled by
S.~Prahl~\cite{Prahl}), and the interior of a melanosome, $\mu_a=1.70\times10^{12}\lambda^{-3.48}$~cm$^{-1}$
($\lambda$ in nm)~\cite{Jacques2013,Prahl}; dotted, the reduced scattering coefficient of skin,
Eq.~\eqref{eq:musp}. Vertical lines: wavelengths of medical lasers (Table~\ref{tab:lasers}). The
shaded band is the optical window.}
\label{fig:spectra}
\end{figure}

What scatters in a tissue is not a molecule but a fluctuation of the refractive index: a
mitochondrion (index about 1.40) in the cytoplasm (1.36), a nucleus, a lipid membrane, a collagen
fibre (1.41--1.47) in the extracellular fluid. These structures are large---from tens of nanometres
to micrometres---and placed without order. Two kinds of scattering coexist. Structures much smaller
than the wavelength scatter as the molecules of the air, with the $\lambda^{-4}$ law of the blue sky
(\LM{1}); structures comparable with or larger than the wavelength scatter as the droplets of a
cloud (\LM{10}): strongly, weakly dependent on the colour, and mostly forward. The result is
described by a few coefficients (panel below): a scattering coefficient $\mu_s$ of the order of
100--1000~cm$^{-1}$, so that light is scattered every 10--100~$\mu$m; a strong preference for
forward scattering, with mean cosine of the scattering angle $g\simeq0.8$--$0.95$; and the
\emph{reduced} scattering coefficient $\mu_s'=\mu_s(1-g)$, the inverse of the distance after which
the direction of the light has been forgotten. Its dependence on wavelength is described well by the
sum of a Rayleigh-like and a Mie-like term~\cite{Jacques2013},
\begin{equation}
\mu_s'(\lambda)=a'\left[f_{\rm Ray}\Big(\frac{\lambda}{500~{\rm nm}}\Big)^{-4}
+(1-f_{\rm Ray})\Big(\frac{\lambda}{500~{\rm nm}}\Big)^{-b_{\rm Mie}}\right],
\label{eq:musp}
\end{equation}
with, for skin, $a'=48$~cm$^{-1}$, $f_{\rm Ray}=0.41$, $b_{\rm Mie}=0.70$, and, averaged over other soft
tissues, $a'=19$~cm$^{-1}$, $f_{\rm Ray}=0.15$, $b_{\rm Mie}=1.09$ (Fig.~\ref{fig:spectra}). A
millimetre of tissue is many scattering lengths: a beam entering it loses its direction within a
fraction of a millimetre and becomes a diffuse glow, which is why a torch held against a finger
lights the whole finger red.

\begin{panel}{Coefficients of a turbid medium}
A thin layer $\ud z$ of tissue removes from a collimated beam the fraction $\mu_a\,\ud z$ by
absorption and $\mu_s\,\ud z$ by scattering; $\mu_a$ and $\mu_s$ are the absorption and scattering
coefficients (cm$^{-1}$), the products of the number density of absorbers or scatterers and their
cross sections (\LM{3}, where the same reasoning gave the attenuation of light by a dilute gas).
The unscattered beam decays as $e^{-(\mu_a+\mu_s)z}$. Each scattering event deflects the light by an
angle $\theta$ with probability $p(\theta)$, and $g=\langle\cos\theta\rangle$. After many events,
light that is scattered $1/(1-g)$ times with small deflections behaves as if it had been scattered
once isotropically: this is why the combination $\mu_s'=\mu_s(1-g)$ governs the diffuse light.

When $\mu_s'\gg\mu_a$, the fluence rate $\Phi$ (W/cm$^2$, the power crossing a small sphere per
unit cross section) obeys the diffusion equation~\cite{WangWu}
\begin{equation*}
\nabla^2\Phi-\mu_{\rm eff}^2\,\Phi=-3(\mu_a+\mu_s')\,S,\qquad
\mu_{\rm eff}=\sqrt{3\mu_a(\mu_a+\mu_s')} ,
\end{equation*}
where $S$ is the source\rev{, the power emitted per unit volume (W/cm$^3$)}. Far from the source $\Phi$ decays as $e^{-\mu_{\rm eff}z}$, and
$\delta=1/\mu_{\rm eff}$ is the \emph{optical penetration depth}. It is not $1/\mu_a$: each photon
travels a zig-zag path much longer than the depth it reaches, and absorption acts along the whole
path. For $\mu_a=0.1$~cm$^{-1}$ and $\mu_s'=10$~cm$^{-1}$, the absorption length $1/\mu_a$ is
10~cm, but $\delta=1/\sqrt{3\times0.1\times10.1}=0.57$~cm.
Near the surface the fluence rate exceeds the incident irradiance, by a factor that can reach 3--5
in skin, because the backscattered light adds to the incoming one.
\end{panel}

% ----------------------------------------------------------------------------
\subsection{Order without crystals: the transparency of cornea and lens}
\label{sec:cornea}
% ----------------------------------------------------------------------------

The cornea is made of the same material as a tendon: fibrils of collagen, of index 1.41, embedded in
a ground substance of index 1.365~\cite{LeonardMeek1997}. A tendon is white and opaque; the cornea,
half a millimetre thick, transmits more than 90\% of visible light. Maurice~\cite{Maurice1957}
noticed that in the stroma of the cornea the fibrils all have the same diameter, about 31~nm, and
run parallel within thin layers, at a regular spacing of about 55--60~nm, and he proposed that the
wavelets they scatter cancel each other, as in a crystal. Electron micrographs showed, however, that
the arrangement is not a perfect lattice. Hart and Farrell~\cite{HartFarrell1969} and
Benedek~\cite{Benedek1971} gave the answer, which is the one of \LM{2} in another form: a perfect
lattice is not needed. What matters is the structure factor $S(q)=|F(\mathbf q)|^2/N$ for the
wave vectors \rev{$q\le2k$} that light can actually transfer, \rev{with}
$2k=4\pi n/\lambda\simeq0.04$~nm$^{-1}$. For such small $q$---that is, over distances of a few
hundred nanometres---the fibrils need only be spread \emph{uniformly}: if every region of that size
contains nearly the same number of fibrils, the fluctuations that scatter are small, and $S(q)\ll1$.
Short-range order, the mutual exclusion of fibrils kept apart by their coats of proteoglycans, is
enough.

\begin{figure}[!htbp]
\centering
\includegraphics[width=\textwidth]{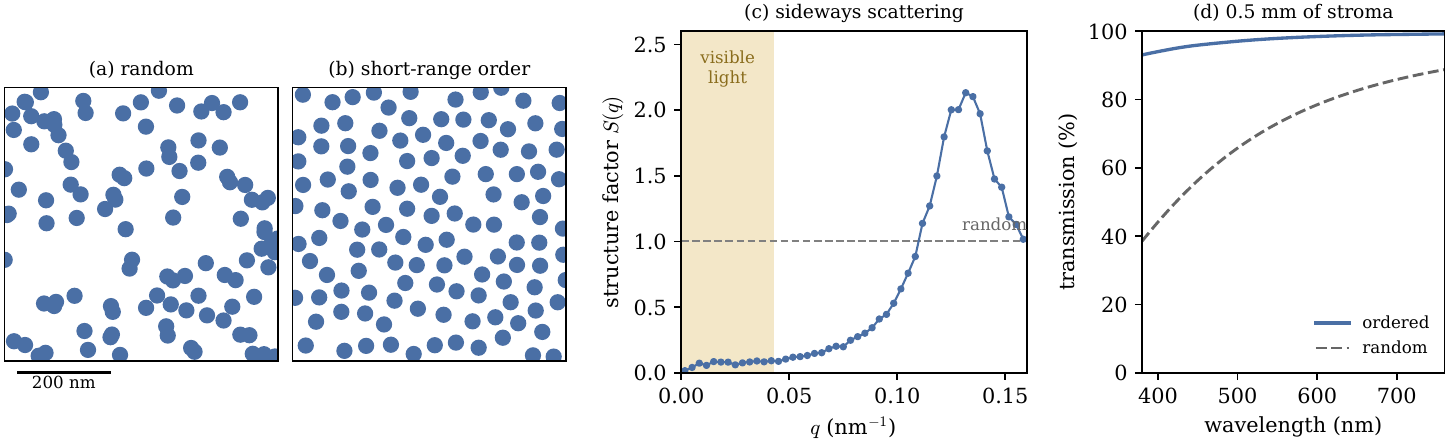}
\caption{Transparency of the corneal stroma in a two-dimensional model. (a) Collagen fibrils (diameter
31~nm, mean spacing 55~nm) placed at random; (b) the same density with the short-range order of hard
disks of diameter 45~nm (Monte Carlo). (c) Structure factor $S(q)$ of arrangement (b); the shaded band
is the range of wave vectors $q\le2k$ that visible light can transfer, where $S\simeq0.06$; for (a),
$S=1$ at all $q$. (d) Transmission of 0.5~mm of stroma, computed with the scattering of thin cylinders
(index 1.411 in 1.365) weighted by $S(q)$, for both arrangements.}
\label{fig:cornea}
\end{figure}

Figure~\ref{fig:cornea} shows it with a simple two-dimensional model. Fibrils of diameter 31~nm, at
the density of the stroma, are placed either at random or as hard disks of effective diameter 45~nm
(the fibril with its coat), a liquid-like arrangement with no long-range order. The structure factor
of the second arrangement, computed from the positions, has a peak at $q\simeq2\pi/(\text{spacing})$,
far outside the range of light, and is about 0.06 within it: the sideways scattering is reduced
some fifteen times. Treating each fibril as a thin dielectric cylinder, 0.5~mm of random stroma
would transmit 44\% of violet and 73\% of green light; the ordered one, 94\% and 98\%. The model is
crude---the fibrils of successive layers cross at large angles, and the light is not always
perpendicular to them---but it shows the essential point: transparency is a property of the
\emph{arrangement}, not of the material. When the cornea swells, after an injury or a failure of the
cells that pump water out of it, the fibrils are pushed apart unevenly, regions without fibrils
appear, $S(q)$ grows at small $q$, and the cornea becomes cloudy~\cite{Benedek1971,MeekKnupp2015}.
The eye lens is transparent for the same reason: its cells are filled with proteins, the
crystallins, at concentrations so high that their short-range order suppresses the fluctuations of
density~\cite{DelayeTardieu1983}. A cataract is the loss of this order, as proteins aggregate into
clusters large enough to scatter.

% ----------------------------------------------------------------------------
\subsection{Chromophores: the oscillators of living matter}
\label{sec:chromophores}
% ----------------------------------------------------------------------------

In the companion essay an absorption line was a resonance of the oscillator, and its strength was
measured by the oscillator strength $f_n$ (\LM{1}). The molecules of life that absorb visible light
have long chains or rings of alternating single and double bonds, along which some electrons move
almost freely: the longer the chain, the lower the resonance frequency, as for a longer spring.
\rev{Since the electrons can move only along the chain, the molecule absorbs light polarized
parallel to it. A Polaroid sheet works in this way: in a stretched film of polyvinyl alcohol the
polymer chains are aligned, and the chains of iodine attached to them---or, in some sheets,
conjugated chains of the polymer itself---absorb the field parallel to them and transmit the
perpendicular one. In tissue the molecules are oriented at random and the effect averages out.}%
\footnote{\rev{Where they are ordered, as the carotenoids of the macula, the eye itself becomes
faintly sensitive to polarization: this is the likely origin of Haidinger's brush, a faint
yellowish figure seen when looking at a uniform field of polarized light, such as the blue sky.}}
Their
oscillator strengths are large, of order one, and their lines are broadened into bands tens of
nanometres wide by the vibrations of the molecule and by the surrounding water. The main absorbers of
tissue are few (Fig.~\ref{fig:spectra}).
\begin{itemize}
\item \emph{Hemoglobin}, in the red blood cells. Its heme group, a porphyrin ring with an iron atom
at the centre, has an intense band near 415~nm (the Soret band), where whole blood absorbs with
$\mu_a\simeq2700$~cm$^{-1}$, and two weaker bands near 540 and 577~nm when it carries oxygen (one,
near 555~nm, without). Blood absorbs violet, blue and green, and transmits red: this is why it is
red. In the red and near infrared, oxygenated and deoxygenated hemoglobin absorb differently, which
is the principle of the pulse oximeter.
\item \emph{Melanin}, in the melanosomes of the epidermis, of hair and of the eye. It absorbs over
the whole spectrum, decreasing smoothly towards long wavelengths, roughly as $\lambda^{-3.5}$; it is
the sunscreen of the skin, and its concentration sets the skin colour.
\item \emph{Water}, 60--80\% of most tissues. Transparent in the visible---it absorbs a little in
the red, which is why it is blue (\LM{10})---it absorbs strongly in the infrared, where its
molecules vibrate: weak overtone bands near 970, 1200, 1450 and 1940~nm, and the fundamental
stretching of the O--H bond near 2.9~$\mu$m, where 1~$\mu$m of water absorbs most of the light.
\item \emph{Proteins and nucleic acids}, which absorb only in the ultraviolet: the aromatic amino
acids near 280~nm, the bases of DNA near 260~nm, the peptide bonds below 220~nm.
\item Minor absorbers with major roles: bilirubin (blue), the carotenoids, the flavins, and the
mitochondrial enzyme cytochrome-$c$ oxidase, with weak bands in the red and near infrared.
\end{itemize}
The absorption coefficient of a tissue is the sum of those of its components weighted by their
volume fractions: a few per cent of blood, 60--80\% of water, and melanin only in the epidermis
(Table~3 of Ref.~\cite{Jacques2013}).

% ----------------------------------------------------------------------------
\subsection{How deep light goes: the optical window}
\label{sec:window}
% ----------------------------------------------------------------------------

\begin{figure}[!htbp]
\centering
\includegraphics[width=0.72\textwidth]{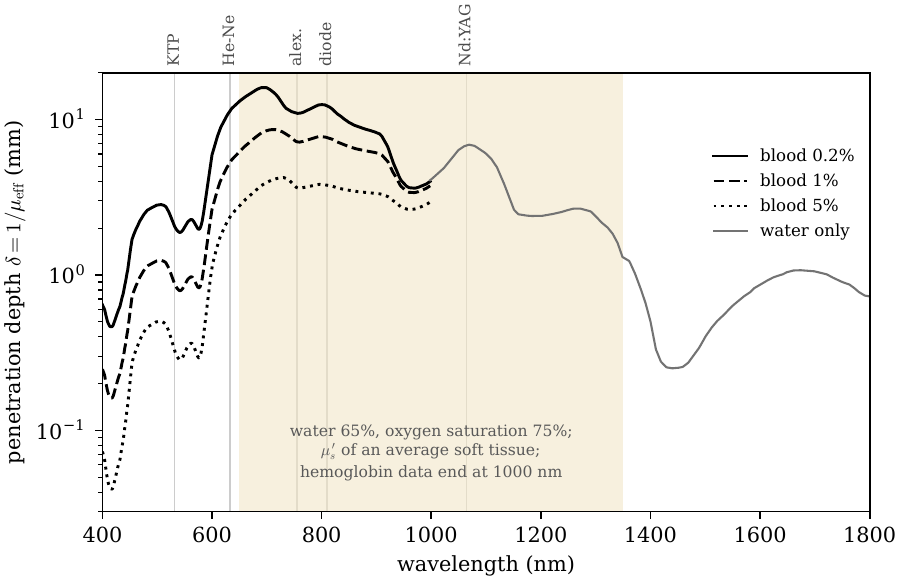}
\caption{Optical penetration depth $\delta=1/\mu_{\rm eff}$ in a soft tissue (diffusion approximation;
water 65\%, blood volume fraction 0.2\%, 1\% and 5\%, oxygen saturation 75\%; reduced scattering of an
average soft tissue, Eq.~\eqref{eq:musp}). Beyond 1000~nm, where the tabulated hemoglobin data end,
only water and scattering are included. The shaded band is the optical window.}
\label{fig:penetration}
\end{figure}

Absorption and scattering together decide how deep light penetrates (Fig.~\ref{fig:penetration}). In
the ultraviolet and blue, hemoglobin and melanin absorb strongly and scattering is strong: light is
lost within a fraction of a millimetre. Beyond 600~nm the absorption of hemoglobin drops by two
orders of magnitude, scattering decreases, and water still does not absorb: between about 650 and
1350~nm lies the \emph{optical window} of tissue, where light reaches depths of several millimetres
to a centimetre. Beyond it the vibrations of water close the window again: at 1450 and 1940~nm, and
completely beyond 2.5~$\mu$m~\cite{Jacques2013,Ash2017}.

The window is visible to the naked eye: a hand held in front of a strong lamp glows red at the edges,
because only red light gets through a centimetre of tissue. It also explains a small puzzle,
\emph{why veins look blue} although blood is dark red~\cite{Kienle1996}. Blue light penetrates only a
fraction of a millimetre into the skin and is backscattered before reaching a vein: over the vein it
comes back as it does elsewhere. Red light penetrates deeper, reaches the vein and is absorbed there.
The light coming back from above the vein has therefore lost more red than blue with respect to the
surrounding skin; it is still reddish in absolute terms, but the eye, comparing it with its
surroundings, sees it as bluish. The window is also the working range of near-infrared spectroscopy
of the brain, of optical tomography, and of most therapies that must reach below the surface.

% ----------------------------------------------------------------------------
\subsection{What happens to the absorbed energy}
\label{sec:fate}
% ----------------------------------------------------------------------------

\begin{figure}[!htbp]
\centering
\includegraphics[width=0.86\textwidth]{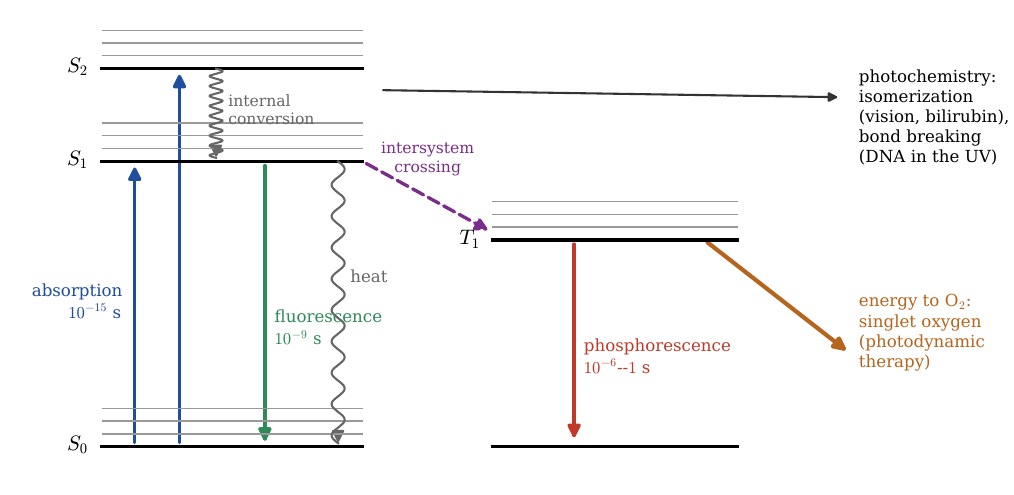}
\caption{Jablonski diagram: the paths of the energy absorbed by a molecule. $S_0$, $S_1$, $S_2$:
singlet states; $T_1$: triplet state; thin lines: vibrational levels. Typical times are indicated.}
\label{fig:jablonski}
\end{figure}

A classical oscillator returns the energy it absorbs either as radiation or, through its damping, as
heat. A molecule has more possibilities, and they are best described with its energy levels, in the
Jablonski diagram of Fig.~\ref{fig:jablonski}. Absorption takes the molecule from its ground
state $S_0$ to an excited singlet state $S_1$ or $S_2$ \rev{(in a singlet state the spins of the two
outermost electrons are antiparallel; in a triplet state, $T$, they are parallel)} in about $10^{-15}$~s, the duration of an
optical period. Within picoseconds, the molecule loses its excess vibrational energy to the
surroundings and falls to the lowest level of $S_1$. From there it can:
\begin{itemize}
\item return to $S_0$ by emitting a photon, \emph{fluorescence}, in a few nanoseconds; the photon has
less energy than the absorbed one (Stokes shift), because part was left as vibration. Fluorescence is
the basis of a large part of biological imaging, from the autofluorescence of NADH and flavins to the
green fluorescent protein, which can be attached to any protein of a living cell~\cite{Tsien1998};
\item return to $S_0$ without radiating, by \emph{internal conversion}: the energy becomes vibration
and then heat. For most strongly absorbing biological molecules---hemoglobin and melanin among
them---this is by far the dominant path, and absorbed light simply warms the tissue;
\item pass to a triplet state $T_1$ (\emph{intersystem crossing}), which lives microseconds to
seconds because its return to $S_0$ is forbidden, like the oxygen lines of the aurora (\LM{10}).
During this long life it can transfer its energy to an oxygen molecule, whose ground state is itself
a triplet, and create \emph{singlet oxygen}, a highly reactive species: this is the mechanism of
photodynamic therapy (Sec.~\ref{sec:photochem});
\item react: the excited molecule can change its shape (\emph{photoisomerization}) or break or form
bonds. The first step of vision is the isomerization of retinal in rhodopsin (\LM{10}); in the
ultraviolet, adjacent bases of DNA bind to each other.
\end{itemize}
Table~\ref{tab:molecular} summarizes these paths and their biological effects. The quantum aspect is
essential here: whether a molecule can react depends on the energy of \emph{one} photon, not on the
intensity of the light. \rev{The energy of a photon is $E=h\nu=hc/\lambda$, with $h$ Planck's
constant and $c$ the speed of light; in practical units,
\begin{equation*}
E\,[\mathrm{eV}]\simeq\frac{1240}{\lambda\,[\mathrm{nm}]},
\end{equation*}
where one electronvolt, $1.6\times10^{-19}$~J, is the energy an electron gains across a potential
difference of one volt.} A photon of 300~nm carries 4.1~eV, of 500~nm 2.5~eV, of 1000~nm 1.24~eV;
a covalent bond is a few electronvolts. This is why ultraviolet light breaks molecules and infrared
light only warms them, however intense.

\begin{table}[!htbp]
\centering\small
\caption{Molecular mechanisms after the absorption of light.}
\label{tab:molecular}
\begin{tabular}{>{\raggedright\arraybackslash}p{0.2\textwidth}>{\raggedright\arraybackslash}p{0.42\textwidth}>{\raggedright\arraybackslash}p{0.27\textwidth}}
\toprule
Mechanism & What happens & Biological effect\\
\midrule
Electronic excitation & an electron is raised to an excited state & activation of the molecule\\
Internal conversion & the energy becomes vibration, without emission & heating\\
Fluorescence & a photon of lower energy is emitted & diagnostics, imaging\\
Photoisomerization & the molecule changes shape & vision; phototherapy of jaundice\\
Photochemical reaction & bonds are broken or formed & DNA damage; vitamin D synthesis\\
Energy transfer to O$_2$ & a triplet state creates singlet oxygen & oxidative damage; photodynamic therapy\\
Photoionization & a high-energy photon removes an electron & ions and radicals\\
\bottomrule
\end{tabular}
\end{table}

% ----------------------------------------------------------------------------
\subsection{Ultraviolet and visible light in everyday life}
\label{sec:uv}
% ----------------------------------------------------------------------------

The ultraviolet is conventionally divided into three bands~\cite{CIE}: UV-C (100--280~nm), absorbed by
the ozone of the stratosphere and absent from sunlight at the ground; UV-B (280--315~nm); and UV-A
(315--400~nm). Their effects follow from the spectra of Sec.~\ref{sec:chromophores} and the energy of
the photons.
\begin{itemize}
\item \emph{UV-C} is absorbed by the bases of DNA, near 260~nm, and kills cells and microorganisms;
the 254~nm line of mercury lamps is used to sterilize air, water and surfaces.
\item \emph{UV-B} penetrates the epidermis. In DNA it binds adjacent thymines into dimers, the main
cause of sunburn and of skin cancer~\cite{SinhaHader2002}; in the same layer it converts
7-dehydrocholesterol into previtamin D$_3$, our main source of vitamin D~\cite{Holick2007}. One band,
two opposite effects: the dose of sun is a balance.
\item \emph{UV-A} reaches the dermis; it is absorbed less by DNA directly but produces reactive
oxygen species through other chromophores, and contributes to the ageing of the skin.
\item \emph{Visible light} acts mainly through specific pigments: the opsins of the retina, and in
newborns bilirubin, whose excess causes jaundice. Blue light at 460--490~nm isomerizes bilirubin
into forms that the body can excrete without processing them in the liver; phototherapy of neonatal
jaundice, discovered by chance in an English hospital in the 1950s, is one of the most widespread
medical uses of light~\cite{MaiselsMcDonagh2008}.
\end{itemize}

% ----------------------------------------------------------------------------
\subsection{\texorpdfstring{\rev{Light made by living matter: the bobtail squid}}{Light made by living matter: the bobtail squid}}
\label{sec:squid}
% ----------------------------------------------------------------------------

{\revon
So far light has entered tissue from outside. Some organisms make it themselves, and one small
animal, the Hawaiian bobtail squid \emph{Euprymna scolopes}, a few centimetres long, runs through
the topics of this section in reverse: its light is made by chromophores and then shaped by tissue
that reflects, spreads, filters and shuts it off.

\emph{Chemistry instead of a photon.} In fluorescence (Sec.~\ref{sec:fate}) the excited state $S_1$
is reached by absorbing a photon; in \emph{bioluminescence} it is reached through a chemical
reaction, and the rest of the Jablonski diagram is unchanged. In luminous bacteria the enzyme
luciferase oxidizes reduced flavin mononucleotide together with a long-chain aldehyde,
\begin{equation*}
\mathrm{FMNH_2+O_2+RCHO\;\longrightarrow\;FMN+RCOOH+H_2O}+h\nu ,
\end{equation*}
and the flavin, left excited and bound to the enzyme, emits blue-green light with a maximum near
490~nm~\cite{NealsonHastings1979}. The photon carries 2.5~eV, and the reaction must deliver it in a
single molecular step; an ordinary step of metabolism, such as the hydrolysis of ATP, releases about
half an electronvolt. Blue-green is also the colour that seawater absorbs least.

\emph{A lamp that hides.} The squid hunts at night in shallow water. Seen from below against the
moonlit surface, its body would be a dark silhouette; the squid erases it by emitting from its
underside light that matches the light coming from above, a camouflage called
\emph{counterillumination}. The light is made by bacteria, \emph{Vibrio fischeri}, that live in a
bilobed light organ in the mantle cavity, and its intensity follows that of the light coming down
from the surface~\cite{JonesNishiguchi2004}.

\emph{An optical bench made of tissue.} Around the bacteria the squid builds the components of an
optical instrument~\cite{McFallNgaiMontgomery1990,MontgomeryMcFallNgai1998}: a thick reflector
behind them, which sends the light downwards; a lens of tissue derived from muscle, in front, which
spreads it; a shutter formed by the ink sac; and yellow filters that adjust its colour. The
reflector is the most instructive piece. It is made of flat platelets of a protein of high
refractive index, reflectin, alternating with thin layers of cytoplasm~\cite{Crookes2004}: a stack of
sheets in the sense of \LM{2}, the same structure that makes the skin of many squids iridescent
(Fig.~\ref{fig:opener}). When each pair of layers has an optical thickness of half a
wavelength,
\begin{equation*}
2\,(n_1d_1+n_2d_2)=\lambda ,
\end{equation*}
the wavelets reflected by successive sheets return in phase and add; with ten or so pairs of layers,
an index contrast of 0.2--0.25 already gives a reflectance of about 80\%. It is the cornea turned
inside out: there, order on a scale much smaller than the wavelength cancels the sideways and
backward wavelets (Sec.~\ref{sec:cornea}); here, order on the scale of half a wavelength makes the
backward ones grow. The lens, like that of the eye, holds a few proteins at very high concentration,
and the organ even carries the opsin of the retina: it can perceive the light it
produces~\cite{Tong2009}.

\emph{Bacteria that count.} A single \emph{V.~fischeri} in seawater makes no light, which nobody
could see anyway. The bacteria synthesize luciferase only when they are dense~\cite{Nealson1970}:
each cell releases a small signalling molecule, an \emph{autoinducer}, whose concentration grows with
the number of cells; above a threshold it switches on the genes of the luminous system, among them
the one that makes more autoinducer, and all the cells light up together. This \emph{quorum
sensing}, first recognized in luminous bacteria, turned out to be a general language with which
bacteria coordinate their collective behaviour, virulence included~\cite{WatersBassler2005}; Bonnie
Bassler's lectures tell the story vividly~\cite{BasslerTED}. A laser physicist will recognize the
pattern: a gain that feeds itself, and a threshold above which the whole population acts as one. Here what
is stimulated is not the emission of each photon, which remains spontaneous, but the switching on of
the whole population: above threshold, the aggregation of the bacteria induces the
bioluminescence---a sort of ``light emission stimulated by bacterial aggregation''.\par}

% ============================================================================
\section{Laser light and tissue}
\label{sec:laser}
% ============================================================================

% ----------------------------------------------------------------------------
\subsection{Three controls: wavelength, time, intensity}
\label{sec:controls}
% ----------------------------------------------------------------------------

The laser (\LM{9}) adds to the wavelength two controls that natural light does not offer. Its light
can be concentrated on a spot of micrometres, and delivered continuously or in pulses from
milliseconds to femtoseconds. Four quantities describe the exposure: the power $P$ (W); the
irradiance $I=P/A$ on a spot of area $A$ (W/cm$^2$); the exposure time or pulse duration $\tau$; and
the fluence, or energy per unit area, $F=I\tau$ (J/cm$^2$). For pulsed lasers one adds the
repetition rate. These quantities, with the wavelength, select the mechanism.

\begin{panel}{\rev{How short pulses are made}}
{\revon
A laser pumped continuously emits continuously; pumped in pulses, by laser diodes or by a flashlamp, it emits \emph{long pulses},
of microseconds to milliseconds, as long as the pump. Shorter pulses need a trick.

\emph{Q-switching} (nanoseconds). The losses of the resonator---its quality factor $Q$---are kept
high by a shutter (an electro-optic or acousto-optic switch, or a saturable absorber) while the pump
builds up a large population inversion; when the shutter is suddenly opened, the stored energy comes
out in a single giant pulse, a few round trips of the resonator long: typically 5--20~ns, with peak
powers of megawatts.

\emph{Mode locking} (picoseconds and femtoseconds). A laser resonator of length $L$ oscillates on
many frequencies at once, its longitudinal modes, spaced by $c/2L$. If their phases are locked
together, they add up in step once per round trip and form a train of short pulses; the more modes,
the shorter the pulse, which lasts roughly the inverse of the total bandwidth. Nd:YAG, with a narrow
gain band, gives tens of picoseconds; Ti:sapphire and Yb-doped crystals and fibres, with broad bands,
give 10--500~fs. For surgery the pulses are amplified, after being stretched in time to keep their
peak power below the damage threshold of the amplifier, and compressed afterwards (\emph{chirped pulse
amplification}, Nobel Prize 2018).

\emph{Attoseconds} ($1~{\rm as}=10^{-18}$~s) are reached by focusing femtosecond pulses into a gas:
the electrons, torn away and driven back by the field, emit high harmonics in the extreme
ultraviolet, as bursts of tens to hundreds of attoseconds (Nobel Prize 2023). They are a tool to
watch electrons move in atoms and molecules, not yet a medical one.

A useful scale: light travels 30~cm in a nanosecond, 0.3~mm in a picosecond, 0.3~$\mu$m in a
femtosecond. A femtosecond pulse is a thin disc of light, thinner than a cell.
\par}
\end{panel}

\begin{figure}[!htbp]
\centering
\includegraphics[width=0.74\textwidth]{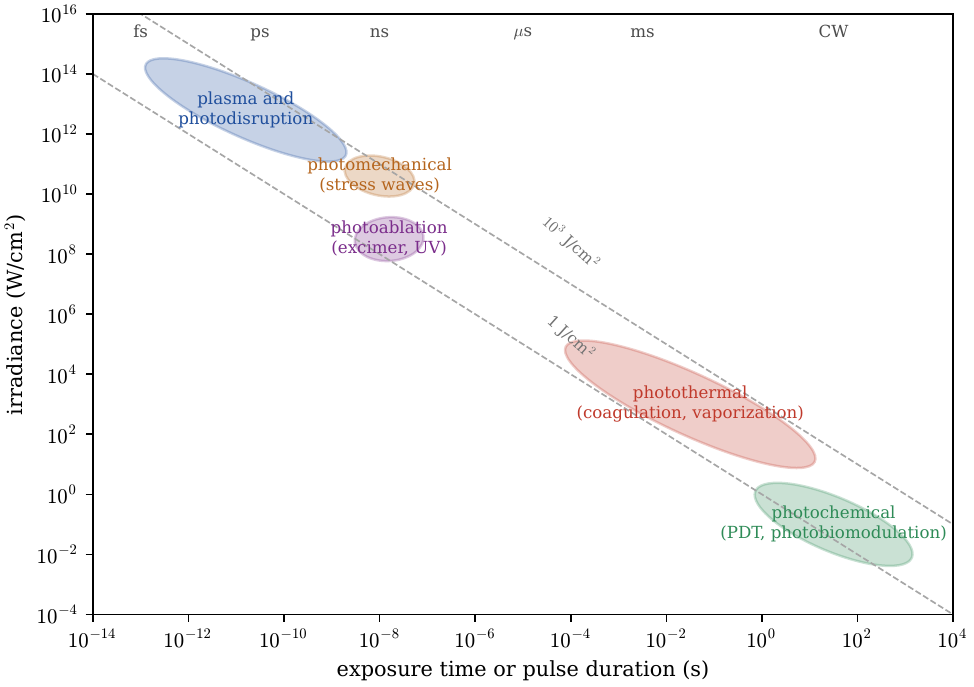}
\caption{Map of laser--tissue interactions (schematic, after Boulnois~\cite{Boulnois1986} and
Niemz~\cite{Niemz}). The regions are spread along the band of fluences between about 1 and
1000~J/cm$^2$ (dashed lines): the mechanism is decided mainly by the time over which the energy is
delivered.}
\label{fig:map}
\end{figure}

The remarkable fact, summarized in the map of Fig.~\ref{fig:map}~\cite{Boulnois1986,Niemz}, is that
all the useful interactions occur within a band of fluences of roughly 1 to 1000~J/cm$^2$: the energy
needed to produce an effect in a cubic millimetre of tissue does not vary much. What varies over
eighteen orders of magnitude is the time over which it is delivered, and with it the irradiance. A
fluence of 10~J/cm$^2$ delivered in 100~s, at 0.1~W/cm$^2$, can drive a photochemical reaction
without heating; in 1~s, at 10~W/cm$^2$, it coagulates; in 10~ns, at $10^9$~W/cm$^2$, it ablates or
launches a pressure wave; in 100~fs, at $10^{14}$~W/cm$^2$, it ionizes and creates a plasma.

\begin{figure}[!htbp]
\centering
\includegraphics[width=0.72\textwidth]{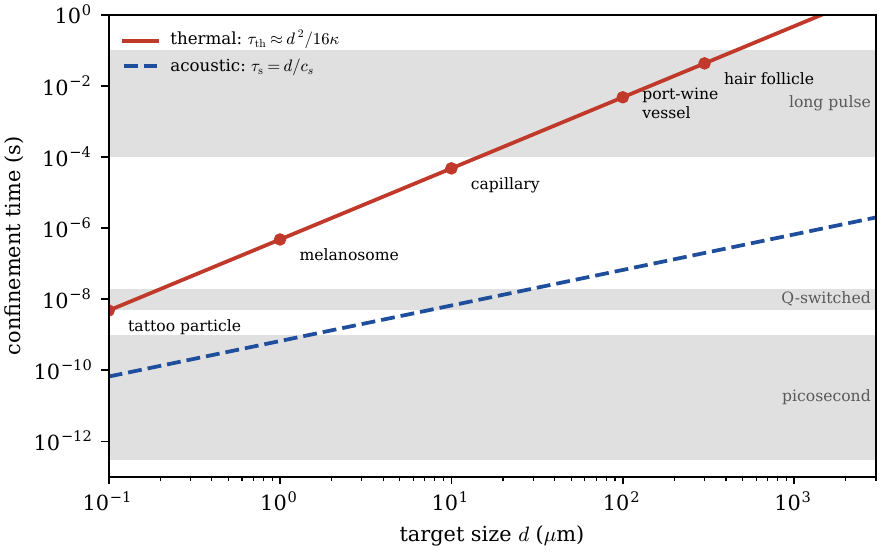}
\caption{Thermal relaxation time, Eq.~\eqref{eq:tauth}, and acoustic confinement time $d/c_s$ against
the size of the target, with the ranges of pulse durations of long-pulse, Q-switched and picosecond
lasers. A pulse shorter than the thermal time confines the heat to the target.}
\label{fig:times}
\end{figure}

The five mechanisms differ in what happens to the absorbed energy before it can leave the absorbing
volume. Two times decide it (Fig.~\ref{fig:times}). Heat spreads by diffusion: from a structure of
size $d$ it leaves in the \emph{thermal relaxation time}
\begin{equation}
\tau_{\rm th}\approx\frac{d^2}{16\,\kappa},
\label{eq:tauth}
\end{equation}
where $\kappa\simeq1.3\times10^{-7}$~m$^2$/s is the thermal diffusivity of tissue (close to that of
water); the numerical factor depends on the shape of the structure and on the definition, and only
the order of magnitude matters~\cite{AndersonParrish1983,Niemz}. A change of pressure leaves at the
speed of sound, $c_s\simeq1500$~m/s, in the \emph{acoustic confinement time} $\tau_s=d/c_s$. If the
pulse is shorter than $\tau_{\rm th}$, the heat stays where it was deposited (\emph{thermal
confinement}); if it is shorter than $\tau_s$, the absorbing volume heats at constant volume and its
pressure rises (\emph{stress confinement}).

% ----------------------------------------------------------------------------
\subsection{Photochemical interactions}
\label{sec:photochem}
% ----------------------------------------------------------------------------

At low irradiance and long exposure---seconds to minutes, below about 1~W/cm$^2$---the temperature
hardly rises, and the effects are those of the excited molecules themselves.

\emph{Photodynamic therapy} \rev{(PDT)} uses a photosensitizer, a molecule administered to the patient that
accumulates preferentially in a tumour and absorbs in the optical window, typically at 630--690~nm.
Irradiated, it passes to its triplet state and transfers the energy to oxygen; the singlet oxygen
produced oxidizes the membranes and proteins of the cells within a fraction of a micrometre, and
they die~\cite{Dolmans2003}. The precursor 5-aminolevulinic acid, for instance, is converted by the
cells themselves into protoporphyrin IX, which is excited at 635~nm. Three things are needed
together---the drug, the light and the oxygen---and this is the source of the selectivity of the
method.

\emph{Photobiomodulation} (formerly ``low-level laser therapy'') uses red and near-infrared light, at
irradiances of tens of milliwatts per square centimetre, to stimulate healing and reduce pain and
inflammation~\cite{Hamblin2017}. The mechanism most often proposed is the absorption of light by
cytochrome-$c$ oxidase, the last enzyme of the respiratory chain in the mitochondria, with a
consequent change in cellular metabolism and signalling~\cite{Karu1999}. The response is reported to
be biphasic: too little light has no effect, too much inhibits. The clinical evidence is uneven and
the mechanism is still debated; what is clear is that the effect, if present, is not a heating, since
the temperature rise at these irradiances is a fraction of a degree.

% ----------------------------------------------------------------------------
\subsection{Photothermal interactions}
\label{sec:photothermal}
% ----------------------------------------------------------------------------

Most medical lasers act by heating. The effect on tissue depends on the temperature reached and on
how long it is held~\cite{Niemz}. Above about 42--45~$^\circ$C (hyperthermia) cells are stressed, and
for long exposures they die; around 60~$^\circ$C proteins denature and the tissue
\emph{coagulates}---it whitens, like the white of an egg, and blood vessels close; at 100~$^\circ$C
water boils and the tissue \emph{vaporizes}; above about 150~$^\circ$C it \emph{carbonizes}. The
damage grows with time as well as with temperature, as a chemical reaction does; it is described by
an Arrhenius integral, $\Omega=\int A\,e^{-E_a/RT(t)}\,\ud t$, as for the burns of the
skin~\cite{Niemz}\rev{, where $A$ is a frequency factor, $E_a$ an activation energy, $R$ the gas
constant and $T$ the absolute temperature; the damage is taken as complete when $\Omega=1$. For skin,
$A\simeq3.1\times10^{98}$~s$^{-1}$ and $E_a\simeq6.28\times10^5$~J/mol~\cite{Niemz}: the large
activation energy makes the rate double every degree or so near 60~$^\circ$C, which is why a few
degrees make the difference between seconds and hours}.

The choice of wavelength decides where the heat is deposited (Table~\ref{tab:lasers}). The
CO$_2$ laser at 10.6~$\mu$m is absorbed by water within about 12~$\mu$m: it vaporizes a thin layer
of tissue and coagulates a thin rim around it, a ``light scalpel'' that cuts with little bleeding.
The Er:YAG laser at 2.94~$\mu$m, at the peak of water absorption, deposits its energy within about
1~$\mu$m and removes tissue layer by layer with very little thermal damage. The holmium (2.1~$\mu$m)
and thulium (1.94~$\mu$m) lasers, absorbed within some 0.4~mm and 80~$\mu$m, work well under water
and through optical fibres, and are used, for instance, to break kidney stones. The Nd:YAG laser at
1064~nm is weakly absorbed and strongly scattered: it heats a volume several millimetres deep and is
used for deep coagulation. In the visible, the argon (488--514~nm), frequency-doubled Nd:YAG (KTP,
532~nm) and pulsed dye (585--595~nm) lasers are absorbed by hemoglobin and treat vascular lesions.

\emph{Selective photothermolysis.} A pulsed laser can do more: it can heat one kind of structure and
spare its surroundings. Anderson and Parrish~\cite{AndersonParrish1983} stated the conditions in
1983: a wavelength absorbed more by the target than by the surrounding tissue; a pulse shorter than
the thermal relaxation time of the target, so that the heat has no time to leak out; and a fluence
sufficient to damage it. Figure~\ref{fig:times} gives the scale. A port-wine stain, a malformation of
vessels some 100~$\mu$m across, has a thermal time of milliseconds, and is treated with pulsed dye
lasers of about a millisecond, at the absorption band of oxyhemoglobin. Hair follicles, a few hundred
micrometres across, are treated with pulses of tens of milliseconds at 755--810~nm, absorbed by the
melanin of the hair and penetrating deep enough to reach the follicle. A melanosome, 1~$\mu$m across,
relaxes in a microsecond; the pigment particles of a tattoo, a tenth of a micrometre, in nanoseconds.
These require Q-switched lasers of a few nanoseconds, or picosecond lasers, and here heating is no
longer the whole story.

% ----------------------------------------------------------------------------
\subsection{Photoablation}
\label{sec:ablation}
% ----------------------------------------------------------------------------

In the deep ultraviolet a single photon carries more energy than a chemical bond: 6.4~eV at the
193~nm of the argon fluoride excimer laser, against 3.6~eV for a carbon--carbon bond. Proteins and the
peptide bonds absorb this light within a fraction of a micrometre. A pulse of about 10~ns breaks so
many bonds in so thin a layer that the fragments are ejected supersonically, carrying the energy with
them; each pulse removes a quarter of a micrometre or so, with a thermally damaged zone of comparable
thickness. Discovered on polymers in 1982~\cite{Srinivasan1982} and applied to the cornea the year
after~\cite{Trokel1983}, \emph{photoablation} is the basis of refractive surgery: by removing a few
tens of micrometres of corneal tissue with a computed profile, the excimer laser reshapes the front
surface of the cornea---the strongest lens of the eye (Sec.~\rev{\ref{sec:surface}})---and corrects myopia,
hyperopia and astigmatism. How much of the process is photochemical and how much is a very fast
heating is still discussed~\cite{VogelVenugopalan2003}; what makes it precise is the shallow
absorption depth and the short pulse.

% ----------------------------------------------------------------------------
\subsection{Photomechanical effects}
\label{sec:photomech}
% ----------------------------------------------------------------------------

When the pulse is shorter than the acoustic confinement time, the absorbing volume heats before it
can expand, and its pressure rises: $\Delta p=\Gamma\,\mu_a F$, with $\Gamma$ (about 0.1--0.2 for
tissue near body temperature) the Gr\"uneisen coefficient\rev{, $\Gamma=\beta c_s^2/c_p$, which combines
the thermal expansion coefficient $\beta$, the speed of sound $c_s$ and the specific heat $c_p$, and
measures how much pressure a given absorbed energy density produces}. A fluence of 1~J/cm$^2$ absorbed by a
pigment with $\mu_a=10^3$~cm$^{-1}$ gives about $10^8$~Pa, a thousand atmospheres. The pressure relaxes as an
acoustic wave, and it can fracture the absorber: this is how Q-switched and picosecond lasers break
the pigment particles of a tattoo into fragments small enough to be removed by the immune system, and
how pigmented lesions are lightened without scars.

At much lower energies, the same thermoelastic waves are a signal. Bell heard the sound of light in
1880, with his photophone~\cite{Bell1880}; today \emph{photoacoustic imaging} illuminates tissue with
nanosecond pulses in the optical window and records with ultrasound detectors the waves launched by
the absorbers---mainly hemoglobin. The image combines the contrast of optical absorption with the
resolution of ultrasound, which is scattered far less than light, and reaches several centimetres in
depth~\cite{WangHu2012}.

% ----------------------------------------------------------------------------
\subsection{Plasma and photodisruption}
\label{sec:plasma}
% ----------------------------------------------------------------------------

At irradiances of order $10^{10}$--$10^{11}$~W/cm$^2$ for nanosecond pulses, and $10^{13}$~W/cm$^2$ for
femtosecond pulses, even a perfectly transparent medium such as water or the cornea becomes
absorbing. The field of the light, approaching the fields that bind the electrons, frees some of them
by absorbing several photons at once\rev{, through virtual levels---that is, intermediate levels that
do not physically exist---so that the photons must arrive within a very short interval}%
\footnote{\rev{By the uncertainty principle, an electron can stay in a virtual level, at an energy
$\Delta E$ away from any real level, only for a time $\Delta t\approx\hbar/\Delta E$: about 0.7~fs for
$\Delta E=1$~eV. The next photon must arrive within this time, and the probability that it does is
proportional to the photon flux. The rate of $k$-photon ionization therefore grows as $I^k$, and
becomes important only at the irradiances of ultrashort pulses.}}
(multiphoton ionization\rev{: five or six photons in the near infrared, to bridge the gap of about
6.5~eV of water~\cite{Vogel2005}; at the highest fields, by tunnelling}). \rev{Where real
intermediate levels exist---impurities, chromophores---the photons can also be absorbed one after
the other (multistep ionization), at much lower intensities.} The free electrons, accelerated by the
field, free others by collisions (avalanche ionization). \rev{The avalanche is a chain reaction,
like the one of an explosion: each free electron frees another, and their number doubles at each
step. Some thirty doublings turn one electron into the $10^9$ that make a plasma in a focal volume of
a cubic micrometre. The first electrons are the seeds of the chain. With nanosecond pulses the seeds
are few and come mostly from multistep ionization of impurities, so that breakdown is partly a
matter of chance; femtosecond pulses create their own seeds by multiphoton ionization of the medium
itself, and the threshold becomes sharp and reproducible (Sec.~\ref{sec:short}).} When the density of free electrons reaches
about $10^{21}$~cm$^{-3}$ a plasma forms---optical breakdown~\cite{VogelVenugopalan2003,Vogel2005}.
The plasma absorbs the rest of the pulse, expands violently, launches a shock wave and leaves a
cavitation bubble: the tissue is torn apart, \emph{photodisruption}.

The key to its use is that the absorption is \emph{nonlinear}, as in the frequency doubling of
\LM{9}: it happens only where the intensity is highest, at the focus, and nowhere else along the
beam. A laser can therefore cut \emph{inside} a transparent tissue without touching its surface.
Nanosecond Nd:YAG lasers open the opaque membrane that sometimes forms behind an artificial lens after
cataract surgery; femtosecond lasers, whose smaller energy produces bubbles of a few micrometres,
cut the flap of the cornea in refractive surgery and the capsule of the lens in cataract surgery.
With femtosecond pulses below the threshold, the low-density plasma can cut single organelles in a
living cell~\cite{Vogel2005}. The same nonlinearity, at still lower intensity, is the principle of
\emph{two-photon microscopy}\rev{, or more generally of multiphoton microscopy}: a fluorescent
molecule is excited by the simultaneous absorption of two near-infrared photons\rev{, through a
virtual level, at a rate proportional to $I^2$}, which happens only at the focus, so that the image
is built point by point from deep inside tissue, in the optical window, without out-of-focus
damage~\cite{Denk1990}. \rev{With three photons, at a rate proportional to $I^3$, the excitation is
confined even more sharply, and longer wavelengths, scattered less, reach deeper: three-photon
microscopy at 1700~nm images the hippocampus of a living mouse through the intact
cortex~\cite{Horton2013}.}

% ----------------------------------------------------------------------------
\subsection{\texorpdfstring{\rev{From the oscillator to temperatures}}{From the oscillator to temperatures}}
\label{sec:ttm}
% ----------------------------------------------------------------------------

{\revon
\emph{Coherent motion and heat.} In the companion essay an electron driven by light was an oscillator
with an amplitude and a phase: its motion was \emph{coherent}, imposed by the field. The power it
takes from the wave, averaged over a period, is
\begin{equation}
\langle\mathbf J\cdot\mathbf E\rangle=\frac{\omega}{2}\,\varepsilon_0\,{\rm Im}\,\chi(\omega)\,|E|^2 ,
\label{eq:absorbed}
\end{equation}
where $\mathbf J$ is the current density of the driven electrons and $\chi$ the susceptibility of the
medium. This power is due entirely to the damping $\gamma$ of the oscillator (\LM{1}): without damping $\chi$ is
real and the oscillator gives back to the wave, half a period later, what it took. The damping is not
an abstract friction. It is the collisions---with other electrons, with the vibrating ions, with
impurities---each of which wipes out the memory of the phase. The energy that the field puts into the
ordered motion of the electrons is thus transferred, collision after collision, into their disordered
motion, and the description must change from amplitudes and phases to energies and temperatures.%
\footnote{\rev{This is the first law of thermodynamics, $\Delta U=Q+W$, at work on the scale of the
electrons. The coherent field moves them in an ordered way and does \emph{work} on them,
$\langle\mathbf J\cdot\mathbf E\rangle$; the collisions do not bring energy in from outside, but turn
that ordered motion into disordered motion, raising the internal energy---as a bouncing ball loses,
at each bounce, part of the ordered energy of its fall to the disordered motion of its own molecules
and of the floor's. \emph{Heat} appears only afterwards, as energy flowing between subsystems at
different temperatures: from the electrons to the lattice, the term $G\,(T_e-T_i)$ of the
two-temperature model below, and from a particle to the water around it.}}
It is
the same transition from coherent to incoherent light that multiple scattering produces for the light
itself (Sec.~\ref{sec:turbid}); here it happens to the matter.

\emph{Electrons in a metal: the Fermi sea.} To speak of the temperature of the electrons we need one
ingredient that the classical oscillator does not provide: their statistics. Electrons have spin 1/2,
and like all particles of half-integer spin (fermions) they obey Pauli's exclusion principle: each
orbital state (each state of motion) can hold at most two electrons, one with spin up and one with
spin down---the same rule
that fills the shells of atoms and orders the periodic table. The free electrons of a metal therefore
cannot all sit at the bottom of the band: they fill the levels one by one, from the lowest upwards, up to an energy called the \emph{Fermi level} $E_F$, about 5.5~eV for gold
(Fig.~\ref{fig:fermi}a). At zero temperature every state below $E_F$ is full and every state above it
is empty. At a temperature $T$ the occupation of a state of energy $E$ is given by the Fermi--Dirac
distribution~\cite{AshcroftMermin},
\begin{equation}
f(E)=\frac{1}{e^{(E-E_F)/k_BT}+1},
\label{eq:fd}
\end{equation}
where $k_B$ is Boltzmann's constant, in which the step at $E_F$ is rounded only over a band a few $k_BT$ wide: 0.025~eV at room temperature,
a quarter of an electronvolt at 3000~K (Fig.~\ref{fig:fermi}b). Since $k_BT$ is much smaller than
$E_F$---the \emph{Fermi temperature} $T_F=E_F/k_B$ of gold is about 64\,000~K---the electron gas is
said to be \emph{degenerate}%
\footnote{\rev{In the sense of statistics: the occupation of the levels cannot be described by the
classical Boltzmann distribution, because the Fermi level lies well inside the band, many $k_BT$
above its bottom. In a semiconductor the Fermi level usually lies in the gap, and the electrons are
non-degenerate; it becomes degenerate only when heavy doping or strong excitation brings the Fermi
level into the band. The word has nothing to do with the degeneracy of energy levels in quantum
mechanics---several states with the same energy---which a new interaction, such as a magnetic field
in the Zeeman effect, can lift. The first is a matter of crowding, removed only by diluting or
heating the gas; the second a matter of symmetry, broken by a perturbation.}}: only the electrons within a few $k_BT$ of the Fermi level can take up
heat, because only they find empty states nearby; all the others are blocked. The heat capacity of the
electrons is therefore a small fraction of that of a classical gas of the same density,
\begin{equation}
C_e=\frac{\pi^2}{2}\,n_ek_B\,\frac{T}{T_F}=\gamma_S\,T ,
\label{eq:ce}
\end{equation}
with $n_e$ the density of the free electrons, about 1.6\% of $\tfrac{3}{2}n_ek_B$, and less than 1\% of the heat capacity of the lattice, at room
temperature (Fig.~\ref{fig:fermi}c). This is the key to what follows: the same energy that would warm
the lattice by a few hundred kelvin raises the temperature of the electrons by thousands. The free
electrons created by ionization in water, in tissue or in a plume, instead, are few compared with the
states available to them: they are not degenerate, follow the classical (Maxwell--Boltzmann)
statistics, and have the classical heat capacity $\tfrac{3}{2}n_ek_B$.

\begin{figure}[!htbp]
\centering
\includegraphics[width=\textwidth]{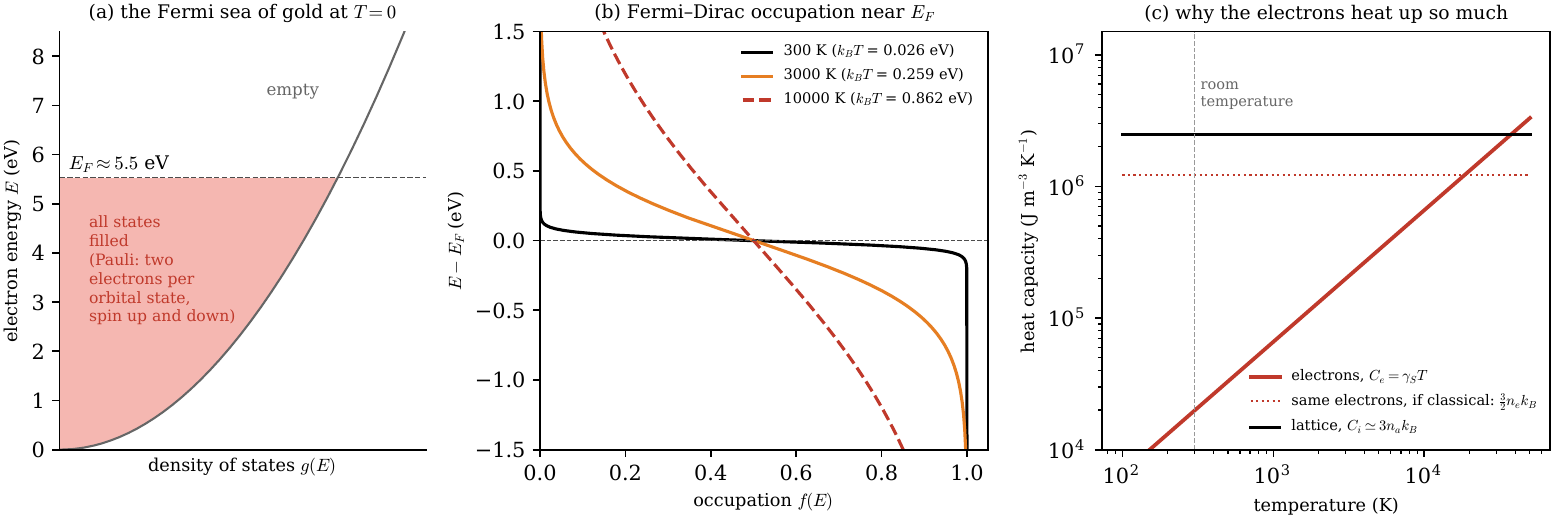}
\caption{\rev{The electrons of a metal (gold) as a degenerate Fermi gas. (a) The Fermi sea: the
free-electron density of states $g(E)\propto\sqrt E$, filled up to the Fermi level at $T=0$. (b) The
Fermi--Dirac occupation~\eqref{eq:fd} near $E_F$ at three temperatures: only a band a few $k_BT$ wide is
affected. (c) Heat capacities per unit volume: electrons, Eq.~\eqref{eq:ce} with
$\gamma_S=66$~J\,m$^{-3}$K$^{-2}$~\cite{LinZhigilei2008}; the same electrons if they were a classical gas;
the lattice.}}
\label{fig:fermi}
\end{figure}

\emph{A cascade of temperatures.} A temperature can be defined only when the populations follow
the thermal law of the system, Boltzmann's for molecules, Fermi--Dirac's for electrons. A laser
that drives one transition empties the lower level and fills the upper one, and the populations take
a shape that no temperature describes (Fig.~\ref{fig:nonthermal}). In a metal, or in any medium with
free electrons, the return to a temperature proceeds in three steps (Fig.~\ref{fig:cascade}). Right
after a short pulse, the absorbed photons have
lifted some electrons by $\hbar\omega$ above the Fermi level, leaving holes below it: the distribution
of the electrons is \emph{non-thermal}, and no temperature can be defined. Collisions among the
electrons redistribute this energy within some hundreds of femtoseconds~\cite{Fann1992}, and the
electrons reach a Fermi--Dirac distribution~\eqref{eq:fd} with a temperature $T_e$ much higher than that of the ions.
Collisions between the electrons and the lattice then bring the two temperatures together, in about a
picosecond. From the second step on, the energy balance is described by the two-temperature
model~\cite{Anisimov1974} (panel below); for pulses shorter than the thermalization of the electrons,
kinetic models that follow the whole distribution are needed~\cite{Rethfeld2002}.
\par}

\begin{figure}[!htbp]
\centering
\includegraphics[width=\textwidth]{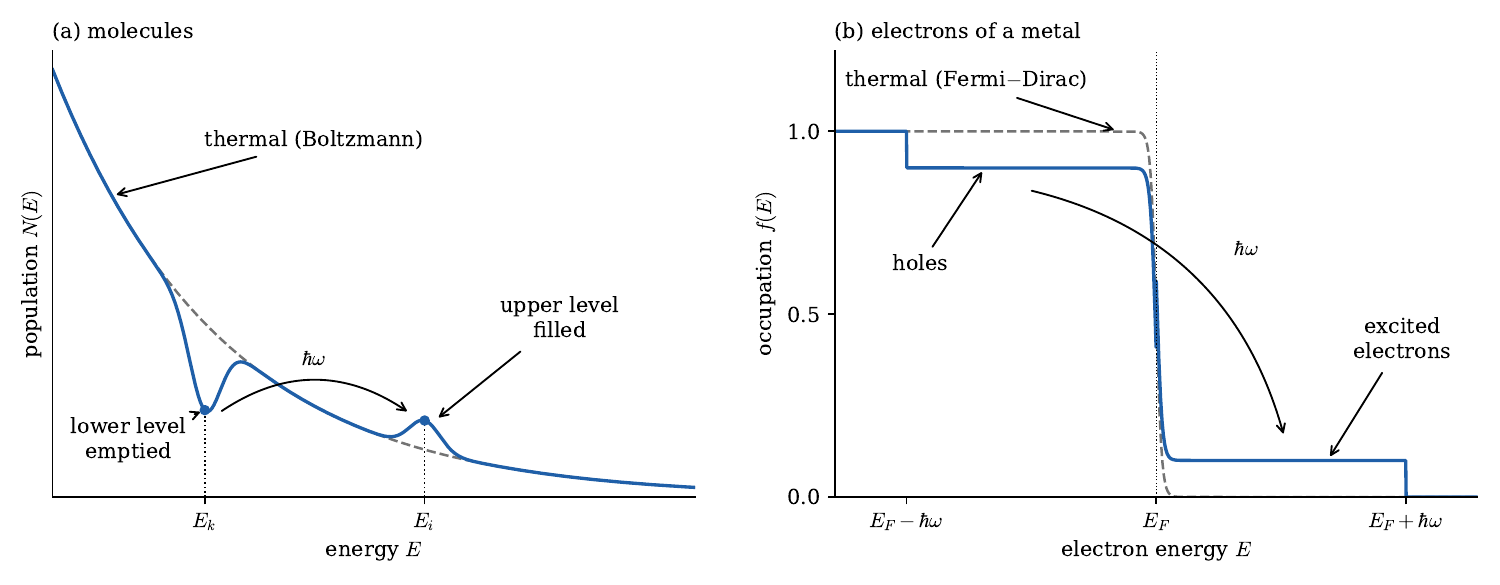}
\caption{\rev{Thermal and non-thermal populations. (a) Molecular levels: the thermal (Boltzmann)
distribution, dashed, and the populations right after a laser tuned to the transition
$E_k\to E_i$ has emptied part of the lower level and filled the upper one (after
Demtr\"oder~\cite{Demtroder}). (b) Electrons of a metal: the thermal (Fermi--Dirac) occupation,
dashed, and the occupation right after a short pulse, with holes below the Fermi level and excited
electrons above it, up to $\pm\hbar\omega$ ($\hbar\omega=2.33$~eV); the excited fraction is
exaggerated for visibility. In neither case can a temperature be defined.}}
\label{fig:nonthermal}
\end{figure}

\begin{figure}[!htbp]
\centering
\includegraphics[width=\textwidth]{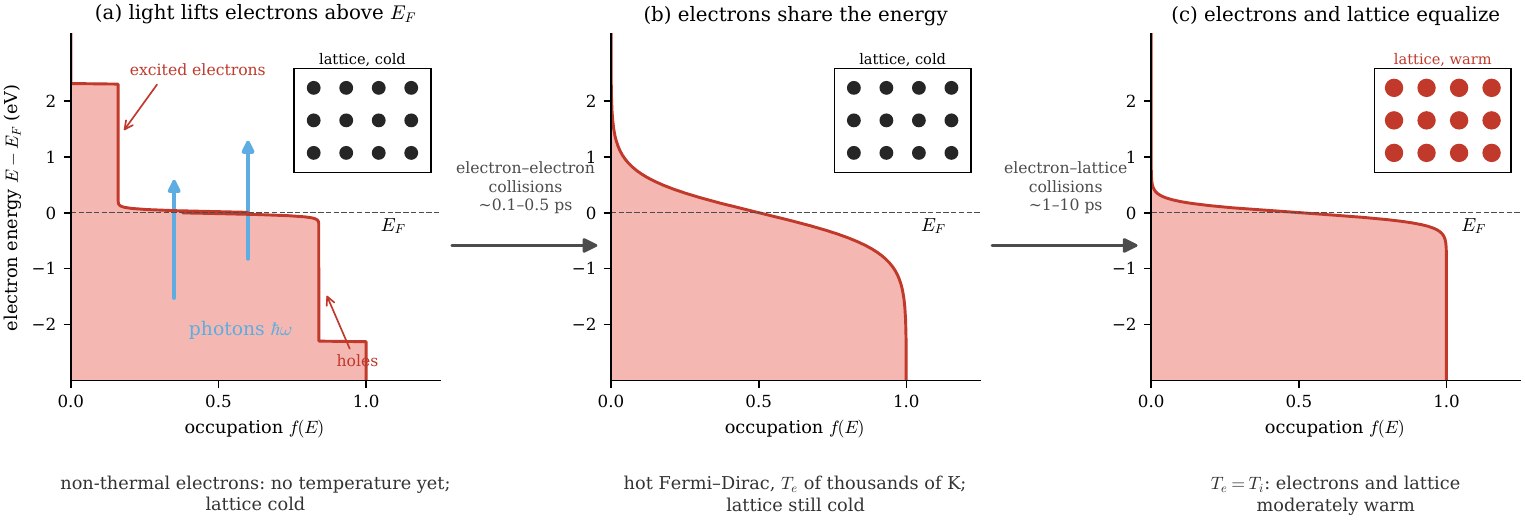}
\caption{\rev{The cascade of temperatures, schematically: occupation $f(E)$ of the electron states and,
in the insets, the ions of the lattice. (a) The photons lift electrons by $\hbar\omega$ above the Fermi
level, leaving holes below it: a non-thermal distribution, with no temperature; the lattice is cold.
(b) Collisions among the electrons give a hot Fermi--Dirac distribution; the lattice is still cold.
(c) Collisions with the lattice bring electrons and ions to the same, moderate temperature. The
fraction of excited electrons in (a) and the rounding of the Fermi edge in (c) are exaggerated for
visibility.}}
\label{fig:cascade}
\end{figure}

\begin{panel}{\rev{The two-temperature model}}
{\revon
Electrons and lattice (ions) are two systems in contact, each with its own temperature:
\begin{align*}
C_e(T_e)\,\frac{\partial T_e}{\partial t}&=\nabla\cdot(k_e\nabla T_e)-G\,(T_e-T_i)+S(\mathbf r,t),\\
C_i\,\frac{\partial T_i}{\partial t}&=G\,(T_e-T_i).
\end{align*}
The light enters only through the source $S$, the absorbed power per unit volume of
Eq.~\eqref{eq:absorbed}; in a layer of absorption coefficient $\mu_a$ and reflectance $R_s$,
$S=(1-R_s)\,\mu_a\,I(t)\,e^{-\mu_a z}$. The heat capacity of the electrons is that of the degenerate Fermi
gas, Eq.~\eqref{eq:ce}, small and proportional to the temperature; that of the lattice is
$C_i\simeq3n_ak_B$, with $n_a$ the density of the atoms (Dulong and Petit), about a hundred times larger at room temperature. The coupling
constant $G$ measures the rate of energy exchange by electron--phonon collisions, and $k_e$ the heat
conduction by the electrons. For gold, $\gamma_S\simeq66$~J\,m$^{-3}$K$^{-2}$,
$G\simeq2\times10^{16}$~W\,m$^{-3}$K$^{-1}$ and $C_i=2.5\times10^6$~J\,m$^{-3}$K$^{-1}$~\cite{LinZhigilei2008}:
the time $C_e/G$ over which the electrons lose their excess energy is about 1~ps at room
temperature, and grows in proportion to $T_e$ when the electrons are hot. For a small particle the
gradient term is replaced by the heat lost through its surface to the surroundings, at a rate set by
the conductance $h_{\rm K}$ of the interface (the Kapitza conductance).
\par}
\end{panel}

\begin{figure}[!htbp]
\centering
\includegraphics[width=\textwidth]{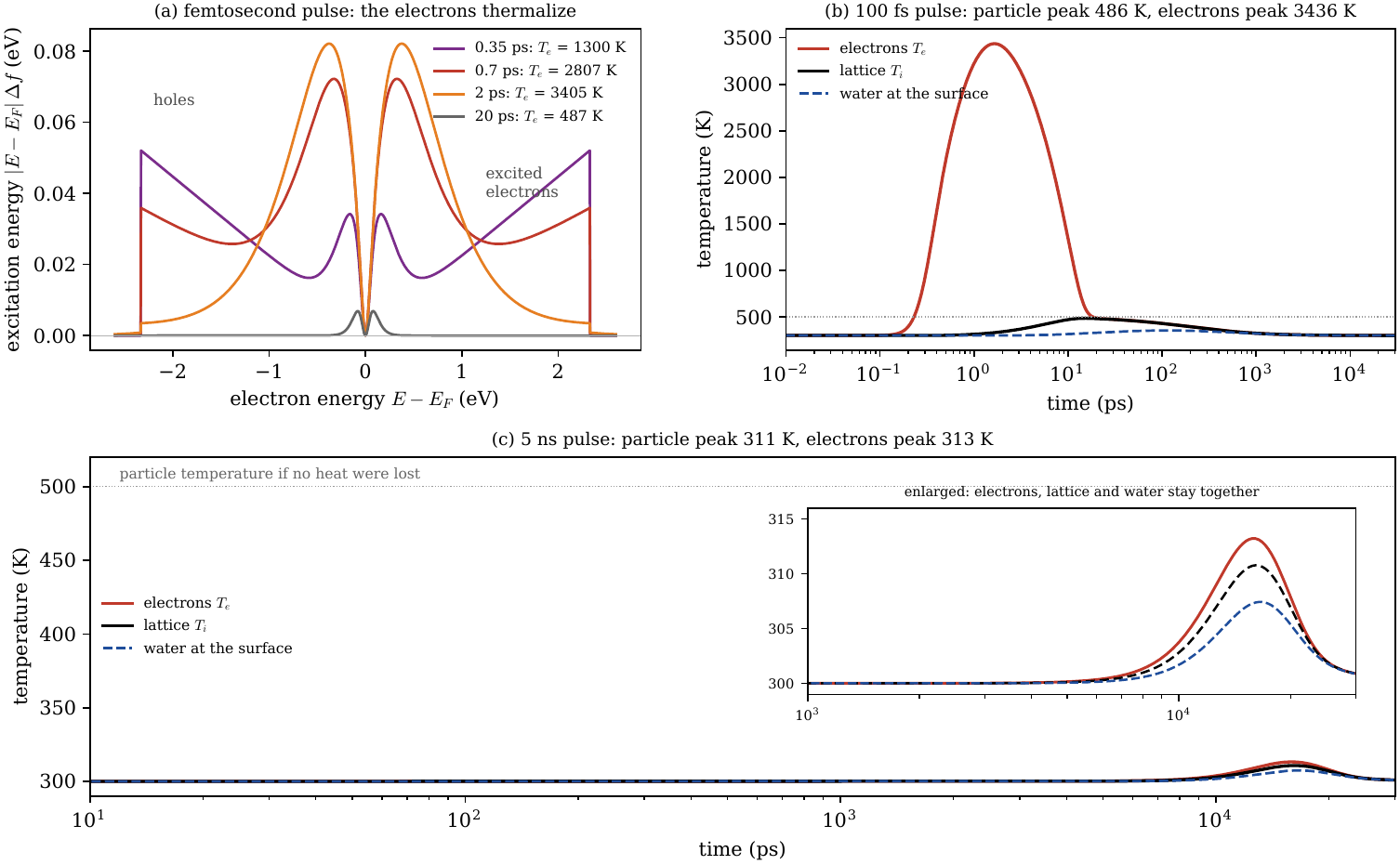}
\caption{\rev{A gold nanoparticle (radius 20~nm) in water absorbs the same energy in 100~fs and in 5~ns.
(a) Femtosecond pulse: energy distribution of the excited electrons and holes,
$|E-E_F|\,|\Delta f(E)|$, with $\Delta f$ the change of occupation with respect to room temperature;
at first a flat non-thermal distribution extending to $\pm\hbar\omega=\pm2.33$~eV (532~nm), then a hot
Fermi--Dirac distribution, which cools as the lattice warms. (b) Temperatures of electrons, lattice and
the water at the surface of the particle, femtosecond pulse. (c) The same, nanosecond pulse (inset:
enlarged). Parameters of gold from Ref.~\cite{LinZhigilei2008}, electron thermalization time 0.5~ps,
interface conductance $1.05\times10^8$~W\,m$^{-2}$K$^{-1}$~\cite{Plech2004}.}}
\label{fig:np}
\end{figure}

{\revon
\emph{A gold nanoparticle in water.} The model can be applied, with measured parameters, to a
system used in medicine to destroy tumours by heat and to cut or open single cells: a gold
nanoparticle in water. Gold nanoparticles absorb strongly near their plasmon resonance---for
spheres a few tens of nanometres across, in the green; for nanorods and nanoshells, in the optical
window, where light reaches them deep in tissue. Accumulated in a tumour and lit continuously or
with long pulses, they heat it selectively~\cite{Hirsch2003}; with short pulses, they create vapour
nanobubbles that cut or open single cells~\cite{Lapotko2009}.
Figure~\ref{fig:np} shows a sphere of 40~nm that absorbs, once in 100~fs and once in 5~ns, the same
energy, enough to warm it by 200~K if none were lost. The electrons are described in three stages: a
non-thermal population that thermalizes in 0.5~ps, the electron gas at $T_e$, the lattice at $T_i$;
the particle gives heat to the water through its surface, with the conductance
$h_{\rm K}\simeq10^8$~W\,m$^{-2}$K$^{-1}$ measured for gold in water~\cite{Plech2004}, and the water conducts it
away. With the femtosecond pulse, the energy is first in a few very hot electrons (Fig.~\ref{fig:np}a):
within a picosecond they have shared it and reached $T_e\simeq3400$~K, while the lattice is still
cold. In some ten picoseconds---longer than 1~ps because $C_e$ grows with $T_e$---the lattice reaches
almost the full 200~K rise; only then, in about a hundred picoseconds, does the heat cross the
interface and warm the water. With the nanosecond pulse, the electrons, the lattice and the water
nearby remain at practically the same temperature at all times, and since the particle passes heat
to the water as fast as it receives it, its temperature rises by little more than 10~K
(Fig.~\ref{fig:np}c). The same energy produces a brief, intense, localized heating with the short
pulse---which, at a few times this energy, boils a thin shell of water and forms a nanobubble---and a
mild, diffuse warming with
the long one, which is what photothermal therapy needs. \emph{Animation~3.1} (file
\texttt{anim3\_electrons.mp4}) shows the electron distribution relaxing, step by step.
\par}

\begin{figure}[!htbp]
\centering
\includegraphics[width=\textwidth]{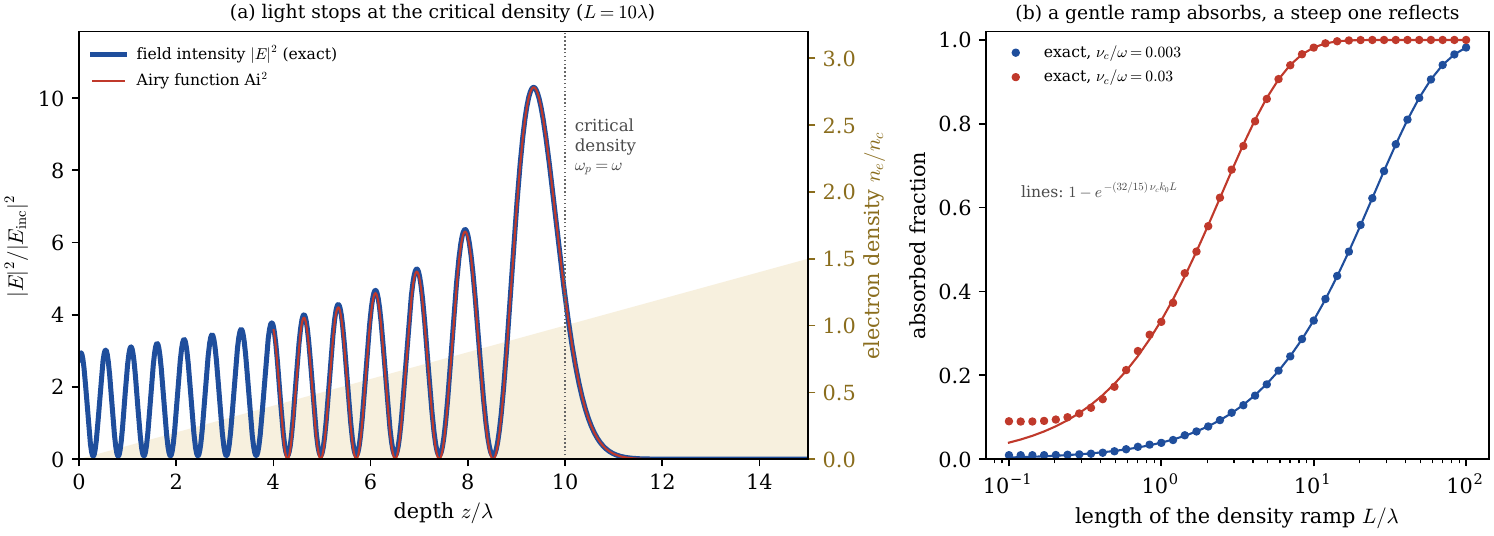}
\caption{\rev{Light reaching a plasma of growing density, as in the plume above an ablated tissue or in
the breakdown region at a focus: normal incidence, electron density growing linearly over a length
$L$ (shaded, right scale), with the Drude permittivity~\eqref{eq:drude} ($\varepsilon_b=1$) and a
collision frequency proportional to the density, $\nu_c$ at the critical density; exact solution of
the wave equation. (a) $|E|^2$ for $L=10\lambda$, $\nu_c/\omega=0.005$, compared with the collisionless
Airy solution: standing waves, swelling of the field before the critical density and evanescent decay
beyond it. (b) Fraction of the light absorbed by the plasma, and thus withheld from the tissue, against
$L/\lambda$ (points); the lines, $1-\exp(-\tfrac{32}{15}\nu_ck_0L)$, are the classical result for a linear
profile~\cite{Kruer1988}, a check of the calculation.}}
\label{fig:plasma}
\end{figure}

{\revon
\emph{The medium changes during the pulse.} How much light actually reaches the tissue, and where it is
absorbed, can change while the pulse is still passing. The free electrons produced by the light---in a
gold particle they are already there; in water, cornea or skin they are created by multiphoton and
avalanche ionization (Sec.~\ref{sec:plasma}); in the plume over an ablated surface they are those of the
ionized material---change the optical response of the medium. They add to the permittivity the
Drude term met in the companion essay for metals (\LM{5}),
\begin{equation}
\varepsilon(\omega)=\varepsilon_b-\frac{\omega_p^2}{\omega(\omega+i\nu)},\qquad
\omega_p^2=\frac{n_ee^2}{\varepsilon_0m},
\label{eq:drude}
\end{equation}
where $e$ and $m$ are the charge and mass of the electron, $n_e$ the density of the free electrons,
$\varepsilon_b$ the contribution of the bound electrons and $\nu$ the collision frequency
of the free ones. Everything depends on how the frequency of the light compares with the plasma
frequency $\omega_p$, that is, on how the electron density compares with the \emph{critical density}
\begin{equation}
n_c=\frac{\varepsilon_0m\,\omega^2}{e^2}\simeq\frac{1.1\times10^{21}~{\rm cm^{-3}}}{\lambda^2[\mu{\rm m}]},
\end{equation}
at which $\omega_p=\omega$. Below it the light propagates through the plasma and is absorbed by
it---inverse bremsstrahlung, the electrons absorbing photons during their collisions with the ions---at
a rate that grows with the square of the density and of the wavelength: this is the shielding by the
plume of Sec.~\ref{sec:short}. At the critical density the light stops. If the density grows gradually,
over a length $L$, the wave equation near the turning point is Airy's equation: the field forms
standing waves in front of the critical surface, swells just before it, and beyond it decays
exponentially, as in a metal (Fig.~\ref{fig:plasma}a)~\cite{Ginzburg1964,Kruer1988}. What is not
absorbed on the way in and out is reflected. A gentle ramp, many wavelengths long, absorbs almost
everything; a steep one acts as a mirror (Fig.~\ref{fig:plasma}b).

The critical density scales as $1/\lambda^2$: about $10^{19}$~cm$^{-3}$ for the CO$_2$ laser at
10.6~$\mu$m, $10^{20}$~cm$^{-3}$ at 2.94~$\mu$m, $10^{21}$~cm$^{-3}$ at 1064~nm, $4\times10^{21}$~cm$^{-3}$ at
532~nm and $3\times10^{22}$~cm$^{-3}$ at 193~nm. A plume becomes opaque to the far infrared at densities a
thousand times lower than to the ultraviolet, which is one reason why shielding matters so much for
long infrared pulses. In the near infrared, the density of $10^{21}$~cm$^{-3}$ used to define optical
breakdown in water~\cite{Vogel2005} is close to the critical density: breakdown is the moment when the
plasma begins to stop the light. And in a solid hit by a femtosecond pulse the density of excited
electrons can exceed the critical one \emph{during} the pulse, since a solid contains
$10^{22}$--$10^{23}$ electrons per cm$^3$: for an instant the dielectric becomes a metal, the light is
absorbed within a skin depth of tens of nanometres, and part of it is reflected. In femtosecond
surgery of the cornea this sets a limit by itself: the plasma that forms at the focus absorbs and
reflects the rest of the pulse, so that the energy deposited, and the size of the bubble that follows,
grow only slowly with the energy of the pulse~\cite{Vogel2005}.
\par}

% ----------------------------------------------------------------------------
\subsection{\texorpdfstring{\rev{No time to thermalize: why shorter pulses are cooler}}{No time to thermalize: why shorter pulses are cooler}}
\label{sec:short}
% ----------------------------------------------------------------------------

\begin{figure}[!htbp]
\centering
\includegraphics[width=0.78\textwidth]{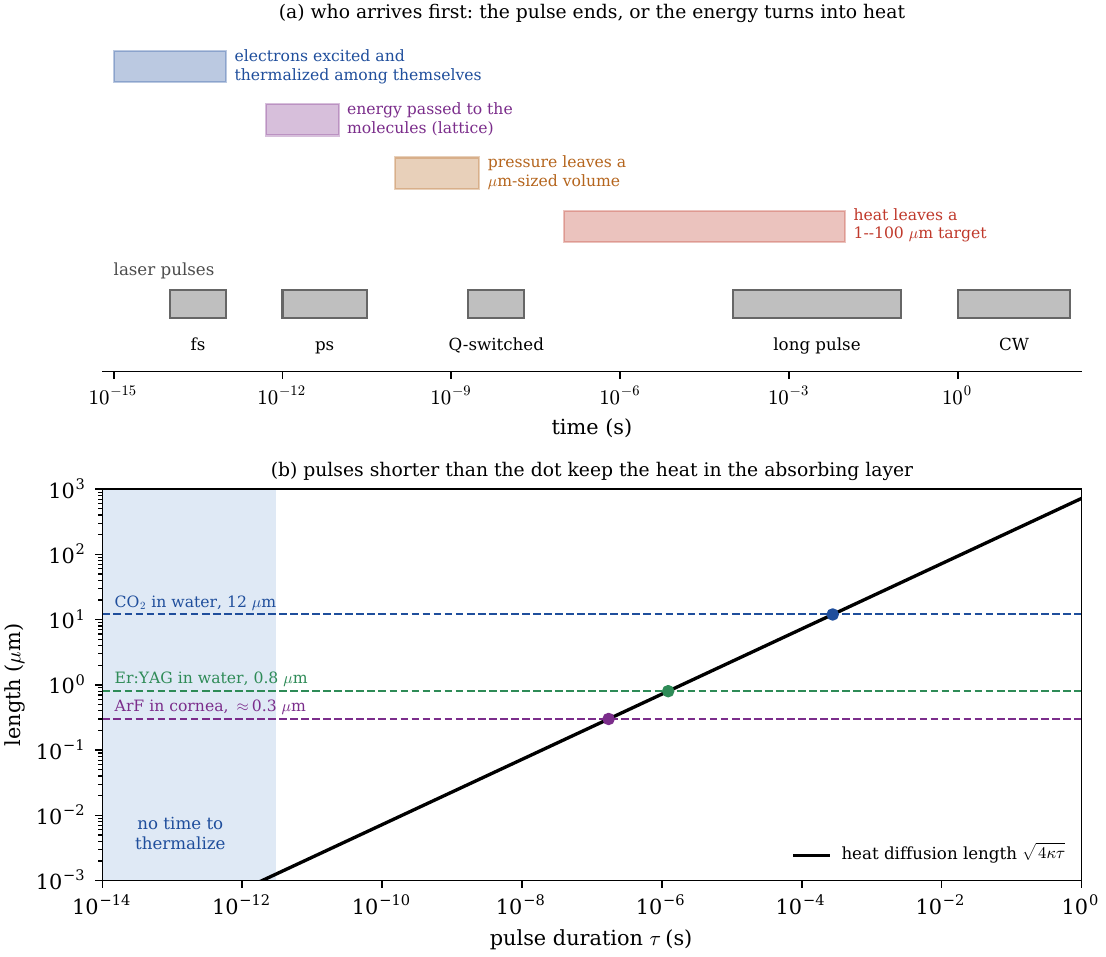}
\caption{\rev{(a) The ladder of times by which absorbed light becomes heat, compared with the durations
of medical laser pulses. (b) Distance $\sqrt{4\kappa\tau}$ travelled by heat during a pulse of duration
$\tau$ ($\kappa=1.3\times10^{-7}$~m$^2$/s), against the absorption depths of the CO$_2$, Er:YAG and ArF
lasers: for pulses shorter than the dots the heat stays within the absorbing layer. Shaded: pulses
that end before the energy is passed from the electrons to the molecules.}}
\label{fig:short}
\end{figure}

{\revon
The map of Fig.~\ref{fig:map} shows that, at equal fluence, the pulse duration selects the
mechanism. There is a second, less obvious role: the shorter the pulse, the less heat it leaves in
the tissue that is \emph{not} removed. The reason is a race between the end of the pulse and the
conversion of the absorbed energy into heat, which proceeds through a ladder of steps, each slower
than the one before (Fig.~\ref{fig:short}a).
\begin{enumerate}
\item In femtoseconds, the light excites electrons---by linear absorption in a chromophore, or by
multiphoton and avalanche ionization in a transparent medium---and the excited electrons share their
energy among themselves.
\item In about 1--10~ps, the electrons pass their energy to the vibrations of the molecules, the
``lattice'' of a solid. Only now is the material hot in the ordinary sense.
\item In nanoseconds, the pressure created by the heating leaves a micrometre-sized volume at the
speed of sound (Sec.~\ref{sec:photomech}).
\item In microseconds to milliseconds, the heat diffuses out of the target, over the distance
$\ell_{\rm th}=\sqrt{4\kappa\tau}$ during a time $\tau$ (Fig.~\ref{fig:short}b).
\end{enumerate}
A pulse that ends before step~2 has deposited all its energy in the electrons: there was \emph{no
time to thermalize} while the light was still arriving. The material in the focal volume is ionized
and, if the energy suffices, expelled, carrying its energy away; what remains for the surrounding
tissue to conduct is a small fraction of a small pulse energy. A nanosecond pulse, instead, overlaps
steps 1 to 3. While it lasts, the energy flows into the lattice, the heated layer begins to expand,
and---in the plasma regime---the plasma created by the leading part of the pulse absorbs the rest
of it, and turns it into heat and into a larger shock wave and bubble.

\par}
{\revon
The race can be followed with the two-temperature model of Sec.~\ref{sec:ttm}, in a schematic form
with constant heat capacities and arbitrary units (Fig.~\ref{fig:ttm}): the electrons absorb the pulse,
the ions are heated only by collisions with them, and time is measured in units of the thermalization
time of step~2, $\tau_{ei}=C_e/G$.
Two ways out are added. Very hot electrons leave the target, by emission and by dragging out the
ionized layer, at a rate that is negligible below a threshold temperature and fast above it: they form
a \emph{plume} of plasma and vapour in front of the surface, which carries energy away. And the plume,
once it has had the time to build up in front of the target, absorbs the light that is still arriving
(inverse bremsstrahlung of its free electrons) and \emph{shields} the target; part of what it absorbs
returns to the surface as heat. The ions, finally, lose their heat slowly, by diffusion into the
surroundings. The same energy, above the threshold, is delivered once in a pulse twenty times shorter
than $\tau_{ei}$, once in a pulse twenty times longer. With the short pulse, $T_e$ shoots up far above
the threshold before the ions can respond; the plume forms only after the pulse has ended---it expands
at $10^3$--$10^4$~m/s, less than a nanometre in 100~fs---so that it shields nothing, and it carries
away most of the energy; $T_e$ falls within a fraction of $\tau_{ei}$, and the ions are hardly warmed.
With the long pulse, the electrons pass their energy to the ions as fast as they receive it, and the
plume forms \emph{during} the pulse: it intercepts a large part of its tail, and returns part of it to
the surface as heat. The two temperatures equalize and then decay together, slowly, as the heat
diffuses into the surrounding tissue. The model is schematic---the numbers are in arbitrary units, the
time of heat diffusion is compressed, and the escape term stands for several processes---but it
captures the point: what is not given the time to become heat leaves the target as something else,
and a short pulse delivers all its energy before the plume can stand in its way.
\emph{Animation~3.2} (file \texttt{anim3\_cold.mp4}) shows the two cases side by side.

\begin{figure}[!htbp]
\centering
\includegraphics[width=\textwidth]{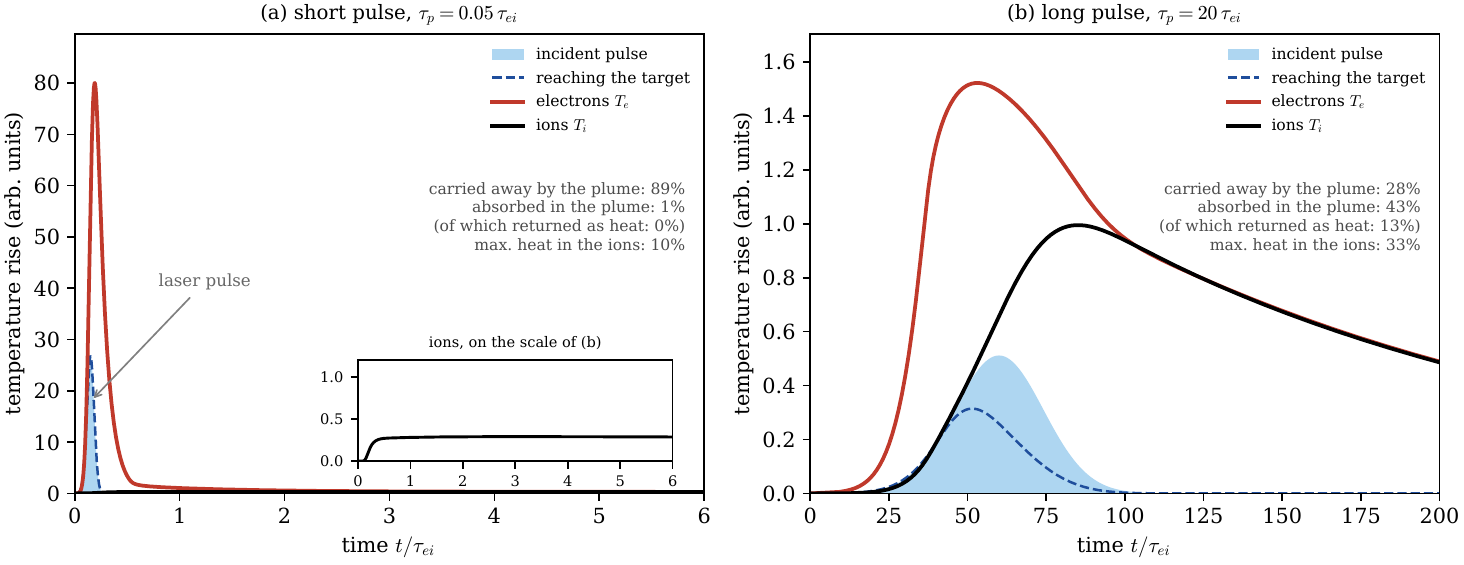}
\caption{\rev{Schematic two-temperature model of a small absorbing target, with escape of hot electrons
and ablated material (the plume) above a threshold, shielding of the incident light by the plume, and
slow heat diffusion. Electron (red) and ion (black) temperature rises for the same incident energy,
delivered (a) in a pulse much shorter than the electron--ion thermalization time $\tau_{ei}$ and (b) in
a pulse much longer; blue, the incident pulse and (dashed) the part that reaches the target. In (a) the
plume forms after the pulse, carries away most of the energy, and the ions are barely heated (inset, on
the scale of b); in (b) the plume intercepts much of the pulse, and electrons and ions equalize and then
cool together. The energy budget is given in each panel. Parameters: $C_i/C_e=50$, threshold
$T_{\rm th}=2$, escape rate up to $10/\tau_{ei}$, plume build-up time $2\,\tau_{ei}$, 30\% of the
energy absorbed by the plume returned to the target, diffusion time $150\,\tau_{ei}$.}}
\label{fig:ttm}
\end{figure}

\emph{Inside a tissue: multiple scattering and heat in three dimensions.} In a tissue two more actors
take the stage, and they act on the same two quantities, energy and time. The first is multiple
scattering (Sec.~\ref{sec:turbid}). Except at wavelengths absorbed within a few micrometres---the
excimer, Er:YAG and CO$_2$ lasers---light is scattered many times before it is absorbed, and it
deposits its energy far from where the beam points. A Monte Carlo simulation of the transport of light
at 532~nm in a soft tissue (Fig.~\ref{fig:mc}) shows the consequences. The absorbed energy spreads
sideways to several times the radius of the beam, and is far from the narrow cylinder that the beam
would heat without scattering. Below a broad beam the fluence builds up to almost three times the
incident irradiance, because the light scattered back from deeper layers adds to the incoming one.
And the unscattered light---the only light that still has the direction and the timing of the
pulse---is reduced to a third within about 60~$\mu$m and is practically gone after a few hundred.
It is called \emph{ballistic}, because its photons fly straight, like bullets, without ever being
deflected; the rest, scattered many times, spreads like a drop of ink in water and is called
\emph{diffuse}. Multiple scattering also stretches the pulse in time:
the paths of the photons absorbed below the surface differ by millimetres, and the energy of a
100~fs pulse is absorbed over some tens of picoseconds, half of it after 11~ps. In a scattering tissue
only the ballistic photons still form a femtosecond pulse; the diffuse ones arrive spread over tens
of picoseconds. This is why the
``cold'' nonlinear processes of Sec.~\ref{sec:plasma}---photodisruption, multiphoton
excitation---work in transparent tissues such as the cornea and the lens, or within a few scattering
lengths of the surface, where the ballistic photons can still be focused; deeper, they are limited by
scattering.

\begin{figure}[!htbp]
\centering
\includegraphics[width=\textwidth]{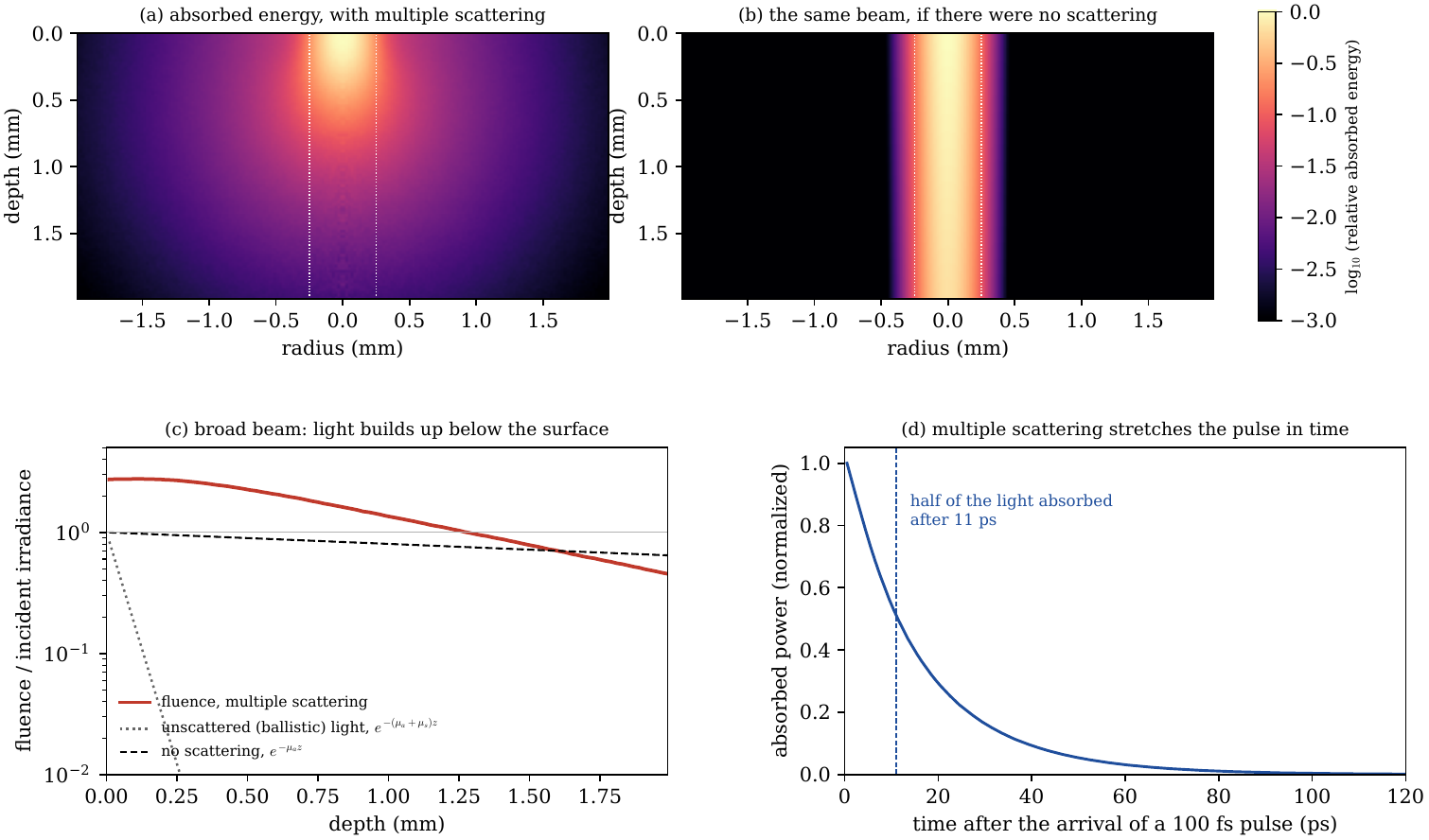}
\caption{\rev{Multiple scattering of light in a soft tissue (Monte Carlo simulation, 400\,000 photon
packets; 532~nm, $\mu_a=2.2$~cm$^{-1}$, $\mu_s=174$~cm$^{-1}$, $g=0.9$, $n=1.4$, Fresnel reflection at
the surface). (a) Absorbed energy for a Gaussian beam of radius 0.25~mm (dotted lines), on a logarithmic
scale; (b) the same beam without scattering. (c) Fluence under a broad beam, normalized to the incident
irradiance, compared with the unscattered (ballistic) light and with the attenuation by absorption
alone. (d) Time at which the light of an ultrashort pulse is absorbed: multiple scattering spreads it
over tens of picoseconds.}}
\label{fig:mc}
\end{figure}

The second actor is the diffusion of heat in three dimensions: from the heated volume it flows in depth,
but also sideways, and from a small target in all directions. Figure~\ref{fig:heat} combines the two
actors in the problem of selective photothermolysis (Sec.~\ref{sec:photothermal}): a small vessel, a
sphere of blood 100~$\mu$m across, 0.3~mm below the surface, illuminated through the tissue by the
scattered light of Fig.~\ref{fig:mc}, receives the same energy in a pulse ten times shorter and in one
ten times longer than its thermal relaxation time, $\tau_{\rm th}=d^2/16\kappa\simeq5$~ms. The short
pulse heats the target before its heat can leave: its temperature rises by about 100~K, and the
coagulated zone hardly exceeds its boundary. The long pulse delivers the same energy, but the heat
flows out in all directions while it is still arriving: the target never exceeds a rise of about
15~K---it is not coagulated at all---and the energy is spread as a faint warming of a much larger
volume. \emph{Animation~3.3} (file \texttt{anim3\_heat.mp4}) follows the two cases in time. At this
scale the pulse duration decides through thermal confinement; at the scale of the electrons, through
thermalization. It is the same race, run twice, on two scales of time and length.
\par}

\begin{figure}[!htbp]
\centering
\includegraphics[width=0.95\textwidth]{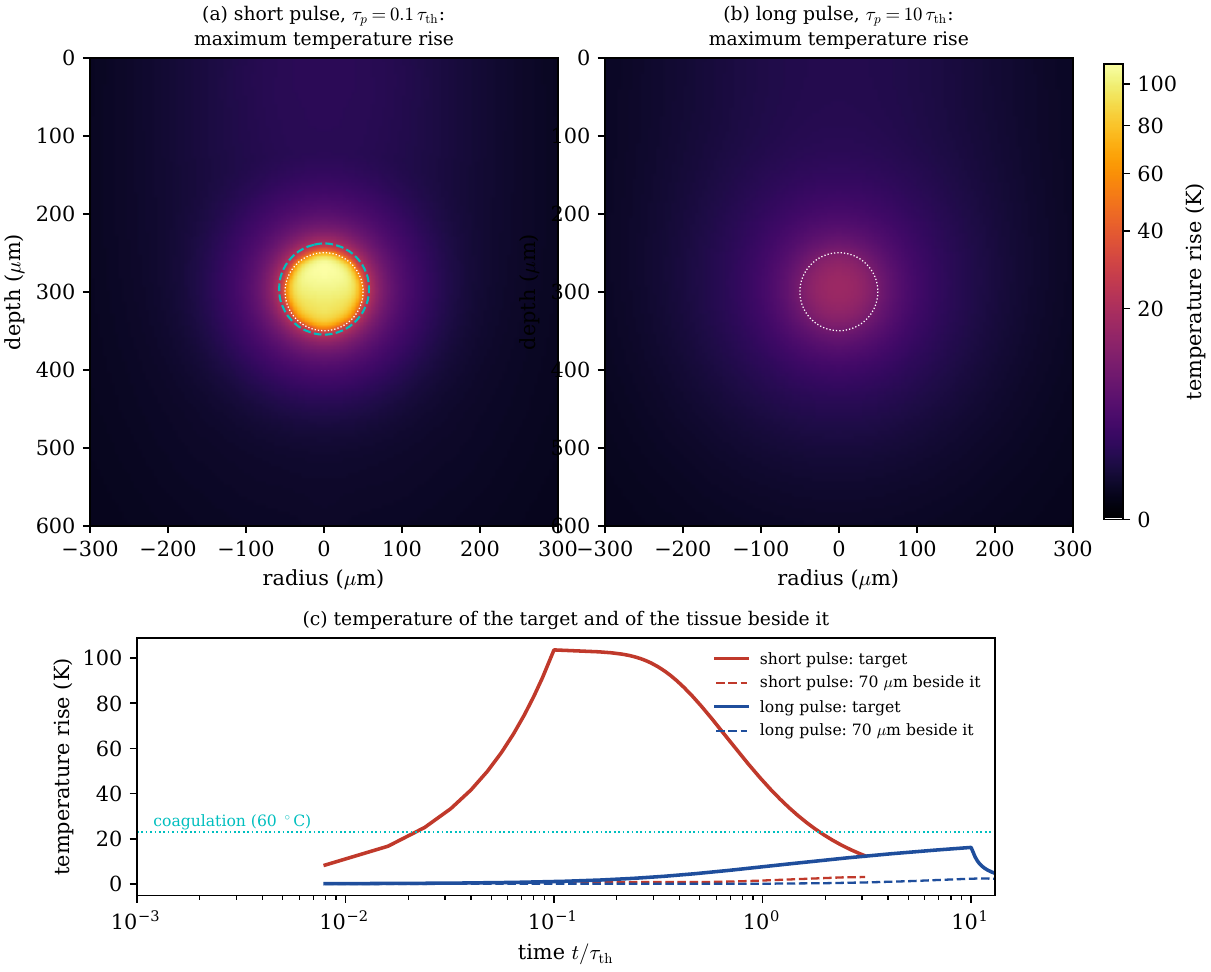}
\caption{\rev{Selective heating of a buried target: a sphere of blood (diameter 100~$\mu$m,
$\mu_a=230$~cm$^{-1}$ at 532~nm, dotted circle) 0.3~mm deep in the tissue of Fig.~\ref{fig:mc},
illuminated by the scattered light computed there (2.5~mJ on a beam of radius 0.25~mm), heat diffusion
in $r$ and $z$ ($\kappa=1.3\times10^{-7}$~m$^2$/s). (a), (b) Maximum temperature rise reached at each
point, for a pulse ten times shorter and one ten times longer than the thermal relaxation time
$\tau_{\rm th}\simeq5$~ms of the target; the dashed contour marks a rise of 23~K (60~$^\circ$C,
coagulation). The colour scale is compressed to show the weaker heating. (c) Temperature at the centre
of the target and 70~$\mu$m beside it.}}
\label{fig:heat}
\end{figure}

{\revon

Two quantitative facts make this precise. First, the threshold for optical breakdown, expressed as a
fluence, decreases with the pulse duration: for pulses longer than about 20~ps it scales as
$\tau^{1/2}$, as expected when the energy is shared with the lattice and diffused during the pulse,
while below that it departs from this law and becomes nearly independent of the duration, and much
more reproducible~\cite{Stuart1995,Stuart1996}. A femtosecond pulse thus needs far less energy to
cut than a nanosecond one---nanojoules to microjoules, against millijoules---and the mechanical
and thermal side effects scale with the energy deposited. Second, the heat that does leak out
during the pulse is confined to the absorbing layer when $\ell_{\rm th}$ is smaller than the
absorption depth (Fig.~\ref{fig:short}b): for the ArF excimer laser, absorbed within about
0.3~$\mu$m of cornea, this is the case for pulses shorter than about 0.2~$\mu$s, and its 10~ns pulses
leave a thermally damaged layer of a fraction of a micrometre; for the Er:YAG laser, absorbed within
1~$\mu$m, it would require pulses shorter than a microsecond, while the clinical pulses of 100~$\mu$s
or more leave a coagulated layer of some tens of micrometres---useful, when bleeding must be
stopped. In material processing, where the same physics applies, ablation with femtosecond pulses
without a molten zone is called ``cold'' ablation~\cite{Chichkov1996}.

Two limits must also be noted. ``Cold'' does not mean ``without heat'': after the pulse, the
recombining plasma and the relaxing electrons still warm the focal volume, only much less than with
longer pulses. And when femtosecond pulses arrive at high repetition rate, megahertz or more, the
interval between them can be shorter than the time the heat needs to leave the focus: the heat of
successive pulses accumulates, and the interaction becomes thermal again~\cite{Vogel2005}.

The same reasoning explains the evolution of the lasers used to remove tattoos
(Sec.~\ref{sec:tattoo}): a pigment particle of 0.1~$\mu$m has a thermal relaxation time of a
nanosecond or less and an acoustic confinement time below 0.1~ns (Fig.~\ref{fig:times}).
Nanosecond pulses heat it but let part of the heat escape; picosecond pulses confine both heat and
stress, and shatter it with lower fluence~\cite{Ross1998}.
\par}

% ----------------------------------------------------------------------------
\subsection{\texorpdfstring{\rev{Unwanted nonlinear and mechanical effects, and how surgery keeps them in check}}{Unwanted nonlinear and mechanical effects, and how surgery keeps them in check}}
\label{sec:others}
% ----------------------------------------------------------------------------

{\revon
At the intensities of laser surgery the response of the medium is no longer linear, as for the
frequency doubling of \LM{9}. Besides the plasma, two nonlinear effects can divert the energy of a pulse
from where the surgeon wants it, and the plasma itself leaves a mechanical trace. None of them is
suppressed one by one; they are kept in check by the choice of the pulse and of the focusing.

\emph{Stimulated Brillouin scattering.} The field of the light compresses the medium where it is
strongest (electrostriction); the incident wave and a weak backscattered one, beating together, drive a
sound wave, which acts as a moving grating and reflects more light backwards. Above a threshold a
sizeable part of the pulse is sent back before it reaches the focus~\cite{Chiao1964}. In the aqueous
media of the eye, with nanosecond pulses, this competes with optical breakdown and makes the energy
delivered to the focus less reproducible~\cite{Vogel1996}. The acoustic grating needs about a
nanosecond to build up, so that with picosecond and femtosecond pulses it has no time to grow.

\emph{Self-focusing.} With ultrashort pulses another nonlinearity takes over: the optical Kerr effect,
$n=n_0+n_2I$, with $n_2$ the nonlinear index. The index is higher at the centre of the beam, which acts as a converging lens on itself;
above a critical power, a few megawatts in water, the beam collapses and breaks into filaments, and
the energy is no longer deposited where the lens focuses it~\cite{Marburger1975,Vogel2005}.

\emph{How they are controlled.} The main control is the \emph{focusing angle}. With a wide cone of
light the irradiance needed for breakdown is reached in a small focal volume at a power far below that
needed for self-focusing and for stimulated scattering, and the plasma remains compact at the focus
instead of growing as a streak towards the lens~\cite{Vogel1996}; ophthalmic lasers, nanosecond
Nd:YAG and femtosecond alike, focus with large numerical apertures. The second control is the
\emph{pulse duration}: the shorter the pulse, the lower the breakdown threshold in energy, the less
room for stimulated scattering, and the smaller the energy left for mechanical effects
(Sec.~\ref{sec:short}). Femtosecond systems work with nanojoules to microjoules per pulse, at powers
of the order of the critical one or below.

\emph{Bubbles and shock waves.} Whatever the pulse, the plasma expands and launches a shock wave, and
the cavitation bubble that follows expands, oscillates and collapses, often asymmetrically, with liquid
jets~\cite{VogelVenugopalan2003}. These motions decide how much mechanical damage a pulse leaves
around the target: for a nanosecond pulse of a few millijoules in the eye, the acoustic transients can
damage cells millimetres away~\cite{Vogel1990}. They are kept small by working just above the threshold
energy. In femtosecond corneal surgery the bubbles of successive pulses are placed side by side, a few
micrometres apart, to cut a surface; if they carry too much energy, or are too close, the gas they
produce cannot escape and infiltrates the stroma as an ``opaque bubble layer'', a known complication
that is controlled by the energy and spacing of the spots and by vents for the gas~\cite{Wei2019}.
And the repetition rate is chosen so that heat does not accumulate between pulses
(Sec.~\ref{sec:short}).
\par}

% ============================================================================
\section{\texorpdfstring{\rev{Applications}}{Applications}}
\label{sec:applications}
% ============================================================================

{\revon
The physics of the previous sections is used every day in hospitals and clinics. This section
reviews the main applications, specialty by specialty, at the level of the physical parameters---
wavelength, pulse duration, fluence---and of the mechanism; clinical protocols are beyond its scope,
and are found in the reviews cited. The medical information is taken from that literature and is
not intended as clinical advice.
\par}

% ----------------------------------------------------------------------------
\subsection{\texorpdfstring{\rev{Dermatology and aesthetic medicine}}{Dermatology and aesthetic medicine}}
\label{sec:derma}
% ----------------------------------------------------------------------------

{\revon
The skin is the organ most accessible to light, and dermatology is where selective photothermolysis
(Sec.~\ref{sec:photothermal}) found its first and widest use. Its targets are three chromophores---
hemoglobin in the vessels, melanin in hair and pigmented lesions, water everywhere---and, in tattoos,
an exogenous one.

\emph{Vascular lesions.} Port-wine stains, telangiectasias and haemangiomas are treated with pulsed dye
lasers at 585--595~nm, near the yellow band of oxyhemoglobin, with pulses of 0.45--10~ms matched to the
thermal relaxation time of vessels of tens to hundreds of micrometres~\cite{Tan1989}. The blood heats,
the vessel wall coagulates and the vessel is later reabsorbed; the epidermis, which also contains
melanin, is protected by cooling the surface with a cryogen spray or a cold window just before the
pulse. For deeper and larger vessels the longer wavelengths of the Nd:YAG laser are used, at the price
of a weaker absorption.

\emph{Hair removal.} The target is the melanin of the hair shaft and bulb, 2--5~mm deep. Wavelengths in
the optical window---ruby at 694~nm, alexandrite at 755~nm, diodes at 800--810~nm, Nd:YAG at
1064~nm---penetrate deep enough, and pulses of 3--100~ms let the heat spread from the pigmented shaft to
the stem cells around it, which contain no pigment~\cite{Grossman1996,Altshuler2001}. The darker the
skin, the more the epidermis competes with the hair: longer wavelengths, which melanin absorbs less, are
then safer.

\emph{Pigmented lesions.} Freckles, age spots and some birthmarks contain melanin in
melanosomes
of about a micrometre, whose thermal relaxation times are below a microsecond. Q-switched lasers of a
few nanoseconds, at 532, 694, 755 or 1064~nm, heat and break them selectively.

\emph{Resurfacing.} The CO$_2$ and Er:YAG lasers, absorbed by water within micrometres
(Table~\ref{tab:lasers}), remove the skin layer by layer, from a few to a hundred micrometres, and the
heat left in the residual layer contracts the collagen and stimulates its renewal. Since 2004 the
treatment has often been \emph{fractional}~\cite{Manstein2004}: the beam is split into an array of
microscopic columns, 0.1~mm or less across, which coagulate or ablate only 5--30\% of the surface; the
untouched skin between them heals each column in days rather than weeks.

\emph{Intense pulsed light} (IPL), often used for the same indications, is not a laser: a flashlamp
emits a broad spectrum, 500--1200~nm, cut by filters. It works by the same selective photothermolysis,
with less selectivity in wavelength.
\par}

% ----------------------------------------------------------------------------
\subsection{\texorpdfstring{\rev{Tattoo removal}}{Tattoo removal}}
\label{sec:tattoo}
% ----------------------------------------------------------------------------

{\revon
A tattoo is made of pigment particles, from tens of nanometres to a few micrometres, deposited in the
dermis by a needle at a depth of 0.5--2~mm. Most of them are taken up by the cells of the immune
system, the macrophages, which cannot digest them and keep them; when a macrophage dies the pigment is
taken up by another. The tattoo is permanent because the particles are too large to be carried away.

The laser does not remove the pigment: it breaks the particles into fragments small enough to be
removed by the lymphatic system and by new macrophages, over the following weeks. This requires
confinement of heat and stress in particles of a tenth of a micrometre (Fig.~\ref{fig:times} and
Sec.~\ref{sec:short}): pulses of nanoseconds, from Q-switched lasers, or better of hundreds of
picoseconds~\cite{Ross1998}. The fluence, a few J/cm$^2$, is delivered in pulses of a few nanoseconds
or less, and the particle is heated by hundreds of degrees and shattered by its own thermal expansion;
a white frosting appears at once on the skin, made of small gas bubbles, and vanishes in minutes.

The wavelength must be absorbed by the ink and not by the skin, and ink colours differ
(Table~\ref{tab:tattoo}). Black ink, mostly carbon, absorbs all wavelengths and is treated with the
Nd:YAG laser at 1064~nm, which penetrates deep and is little absorbed by the melanin of the epidermis;
it is the easiest colour to remove. A red ink absorbs green light and is treated at 532~nm; green and
blue inks absorb red light and are treated with the ruby (694~nm) or alexandrite (755~nm) lasers;
yellow, orange and light colours absorb little and are the hardest~\cite{Bernstein2006}.
Removal usually needs several sessions, typically 5 to 10 or more, at intervals of 6--8 weeks, the
time the immune system needs to clear the fragments. Repeating the irradiation several times in the
same session, after the frosting has faded, has been proposed to speed up the process~\cite{Kossida2012}.

Removal is not without risks. Cosmetic tattoos, in skin tones, white or red, often contain iron
oxides or titanium dioxide, which can be chemically reduced by the laser to darker oxides: the tattoo
\emph{darkens} at once, sometimes permanently~\cite{Anderson1993}. Allergic reactions to the
released pigments, changes of skin pigmentation and, with excessive fluences, scars are also possible.
The wavelength, the fluence and the interval between sessions are chosen to balance these risks
against the speed of removal; the treatment is a medical act, best done by experienced hands.
\par}

\begin{table}[!htbp]
\centering\small
\caption{\rev{Tattoo inks and the lasers used to remove them (Q-switched, nanosecond, or picosecond
pulses)~\cite{Bernstein2006}.}}
\label{tab:tattoo}
\begin{tabular}{>{\raggedright\arraybackslash}p{0.2\textwidth}>{\raggedright\arraybackslash}p{0.25\textwidth}>{\raggedright\arraybackslash}p{0.2\textwidth}>{\raggedright\arraybackslash}p{0.22\textwidth}}
\toprule
Ink colour & Absorbs & Laser & Notes\\
\midrule
Black, dark blue & all wavelengths & Nd:YAG 1064~nm & best response\\
Red, orange, purple & blue--green & KTP 532~nm & orange: slower\\
Green & red & ruby 694~nm, alexandrite 755~nm & slower\\
Light blue & red & ruby 694~nm, alexandrite 755~nm & slower\\
Yellow & violet--blue & 532~nm (weakly) & difficult\\
White, skin tones & little; may darken & test spot first & risk of darkening\\
\bottomrule
\end{tabular}
\end{table}

% ----------------------------------------------------------------------------
\subsection{\texorpdfstring{\rev{Ophthalmology}}{Ophthalmology}}
\label{sec:ophth}
% ----------------------------------------------------------------------------

{\revon
The eye was the first organ treated with lasers, because its transparent media let light reach every
structure, from the cornea to the retina.

\emph{Retinal photocoagulation.} In 1949 Meyer-Schwickerath coagulated the retina with focused
sunlight, and then with a xenon lamp; the argon laser took their place in the late 1960s. Small burns of
the pigmented layer behind the retina, a few hundred micrometres across, made with green light absorbed
by melanin and hemoglobin and pulses of 0.1~s, reduce the demand of oxygen of the peripheral retina and
stop the growth of the abnormal vessels of proliferative diabetic retinopathy, halving the risk of severe
loss of vision~\cite{DRS1981}. Retinal holes are sealed with the same technique.

\emph{Refractive surgery.} The ArF excimer laser at 193~nm reshapes the cornea by photoablation
(Sec.~\ref{sec:ablation}). In PRK (photorefractive keratectomy) the ablation is made directly on the surface,
after the removal of the epithelium; in LASIK (laser-assisted \emph{in situ} keratomileusis) a flap of about 0.1~mm is first cut and lifted, the ablation is made beneath it,
and the flap is laid back. The flap was cut by a mechanical blade and is now cut by a femtosecond laser:
a layer of microscopic plasma bubbles, placed side by side at a set depth inside the transparent
cornea (Sec.~\ref{sec:plasma}). In the most recent technique, SMILE (small incision lenticule extraction),
the femtosecond laser alone cuts a
thin lens of tissue inside the cornea, which is extracted through a small incision~\cite{Sekundo2011}.

\emph{Cataract and its aftermath.} Femtosecond lasers also perform the steps of cataract surgery that
were done by hand: the circular opening of the lens capsule, the fragmentation of the opaque
lens~\cite{Nagy2009}. Months or years after the operation, the capsule behind the artificial lens can
become opaque; a nanosecond Nd:YAG laser, focused on it through the transparent media, opens it by
photodisruption in a few seconds~\cite{AronRosa1980}.

\emph{Glaucoma} is treated by improving the outflow of the aqueous humour through the trabecular
meshwork. Selective laser trabeculoplasty uses pulses of 3~ns at 532~nm, which heat the pigmented cells
of the meshwork selectively, without coagulating the tissue: a direct application of selective
photothermolysis~\cite{Latina1995}.

\emph{Macular degeneration}, in its exudative form, was the first ophthalmic indication of
photodynamic therapy: verteporfin, injected into a vein and excited at 689~nm, closes the abnormal
vessels under the macula~\cite{TAP1999}. It has now been largely replaced by drugs.
\par}

% ----------------------------------------------------------------------------
\subsection{\texorpdfstring{\rev{Surgery, urology and dentistry}}{Surgery, urology and dentistry}}
\label{sec:surgery}
% ----------------------------------------------------------------------------

{\revon
\emph{Cutting and vaporizing.} The CO$_2$ laser, whose light is absorbed within 12~$\mu$m of water, was
the first surgical laser: coupled to an operating microscope, it removes lesions of the vocal cords and
of the larynx with a precision of a fraction of a millimetre and little bleeding~\cite{StrongJako1972};
it is used in gynaecology, neurosurgery and on the skin for the same reasons.

\emph{Stones and prostate.} The holmium laser at 2.1~$\mu$m and the thulium fibre laser at 1.94~$\mu$m
are transmitted by silica fibres and strongly absorbed by water: inside the urinary tract, which is
filled with liquid, the energy of each pulse is released at the tip of the fibre, in a vapour bubble
that carries the light to the stone and fragments it (lithotripsy). The
holmium pulses last some hundreds of microseconds: the bubble is not the cavitation bubble left by a
plasma (Sec.~\ref{sec:plasma}), but water vaporized by linear absorption, which grows while the pulse
is still arriving and lets its tail through. The stone, which contains water too, is broken mainly
by heating~\cite{Chan1999}; earlier lithotripters used shorter pulses to create a plasma on its
surface and break it with the shock wave. The same lasers enucleate the enlarged prostate (HoLEP,
holmium laser enucleation of the prostate)~\cite{FraundorferGilling1998}; the ``GreenLight'' technique, with a
frequency-doubled laser at 532~nm absorbed by hemoglobin, vaporizes it instead~\cite{Malek1998}.

\emph{Veins.} In endovenous laser ablation a fibre is inserted into a varicose vein and slowly withdrawn
while emitting at 810--1470~nm; the heat, absorbed by the blood and by the water of the wall, closes the
vein from inside~\cite{Navarro2001}.

\emph{Dentistry.} The Er:YAG laser at 2.94~$\mu$m, at the peak of water absorption, ablates enamel,
dentine and bone, which contain water, with little heating: the water is vaporized explosively and
tears out the mineral around it~\cite{KellerHibst1989}. Diode lasers at 810--980~nm cut and coagulate the
gums.
\par}

% ----------------------------------------------------------------------------
\subsection{\texorpdfstring{\rev{Oncology}}{Oncology}}
\label{sec:onco}
% ----------------------------------------------------------------------------

{\revon
Photodynamic therapy (Sec.~\ref{sec:photochem}) is approved for skin cancers and precancerous lesions,
with topical precursors of protoporphyrin~IX and red light, and for tumours of the oesophagus, lung and
bladder, with systemic photosensitizers and light delivered by fibres~\cite{Dolmans2003}. The same
porphyrin fluoresces red under blue light, and this is used to see tumours that the eye cannot
distinguish: in brain surgery, patients drink 5-aminolevulinic acid before the operation, the cells of a
malignant glioma accumulate protoporphyrin~IX, and under violet light the tumour glows red, so that the
surgeon can remove it more completely~\cite{Stummer2006}.
\par}

% ----------------------------------------------------------------------------
\subsection{\texorpdfstring{\rev{Diagnostics and imaging}}{Diagnostics and imaging}}
\label{sec:diagnostics}
% ----------------------------------------------------------------------------

{\revon
Light is also a gentle probe, and several common diagnostic tools are direct applications of
Sec.~\ref{sec:tissue}.
\begin{itemize}
\item The \emph{pulse oximeter}, clipped on a finger, measures the transmission at two wavelengths, in
the red (660~nm) and near infrared (940~nm), where oxygenated and deoxygenated hemoglobin absorb
differently (Fig.~\ref{fig:spectra}); the pulsating part of the signal, due to the arterial blood,
gives its oxygen saturation~\cite{SeveringhausHonda1987}.
\item \emph{Near-infrared spectroscopy} applies the same principle through the skull, in the optical
window, to monitor the oxygenation of the brain~\cite{Jobsis1977}.
\item \emph{Optical coherence tomography} uses light of short coherence length, a few micrometres, to
select the light backscattered from a given depth, as an ultrasound scanner selects echoes by their time
of flight; it gives cross sections of the retina with micrometre resolution, and is now routine in every
eye clinic~\cite{Huang1991}.
\item \emph{Photoacoustic} and \emph{multiphoton} imaging (Secs.~\ref{sec:photomech} and~\ref{sec:plasma})
extend optical contrast deeper into tissue, the first by listening, the second by exciting only at the
focus.
\end{itemize}
\par}

% ----------------------------------------------------------------------------
\subsection{\texorpdfstring{\rev{Summary: lasers, targets and safety}}{Summary: lasers, targets and safety}}
\label{sec:targets}
% ----------------------------------------------------------------------------

Table~\ref{tab:lasers} collects the lasers mentioned so far, with the chromophore that absorbs their
light and the mechanism they mainly use; for the infrared lasers, the absorption length of water,
computed from its optical constants~\cite{Segelstein}, shows directly how deep the energy is
deposited. The table is a summary of the logic of this text: choose the wavelength for the target,
the pulse duration for the confinement, the fluence for the effect.

\begin{table}[!htbp]
\centering\small
\caption{Medical lasers, their main targets and mechanisms. For the infrared lasers, $1/\mu_a$ is the
absorption length of pure water.}
\label{tab:lasers}
\footnotesize\begin{tabular}{>{\raggedright\arraybackslash}p{0.19\textwidth}>{\raggedright\arraybackslash}p{0.12\textwidth}>{\raggedright\arraybackslash}p{0.25\textwidth}>{\raggedright\arraybackslash}p{0.32\textwidth}}
\toprule
Laser & Wavelength & Main absorber & Main mechanism, examples\\
\midrule
ArF excimer & 193~nm & proteins, peptide bonds & photoablation: refractive surgery\\
Argon & 488--514~nm & hemoglobin, melanin & photothermal: retina, vessels\\
KTP (doubled Nd:YAG) & 532~nm & hemoglobin & photothermal: vessels\\
Pulsed dye & 585--595~nm & oxyhemoglobin & selective photothermolysis: port-wine stains\\
\rev{Ruby (Q-switched)} & \rev{694~nm} & \rev{melanin; green and blue inks} & \rev{pigmented lesions, tattoos}\\
Diode, He-Ne & 630--690~nm & photosensitizer; cytochrome-$c$ oxidase & photochemical: PDT, photobiomodulation\\
Alexandrite & 755~nm & melanin & selective photothermolysis: hair, pigment\\
\rev{Picosecond (Nd:YAG, alexandrite)} & \rev{532, 755, 1064~nm} & \rev{tattoo pigments} & \rev{photomechanical: tattoo removal}\\
Diode & 810--980~nm & melanin, hemoglobin, water & photothermal: hair, surgery, dentistry\\
Nd:YAG & 1064~nm & weak (scattering-limited, mm) & deep coagulation; Q-switched: tattoos; photodisruption\\
Thulium fibre & 1.94~$\mu$m & water, $1/\mu_a\simeq80~\mu$m & cutting, lithotripsy\\
Ho:YAG & 2.1~$\mu$m & water, $1/\mu_a\simeq0.4$~mm & lithotripsy, cutting under water\\
Er:YAG & 2.94~$\mu$m & water, $1/\mu_a\simeq1~\mu$m & ablation of skin, enamel, bone\\
CO$_2$ & 10.6~$\mu$m & water, $1/\mu_a\simeq12~\mu$m & vaporization, cutting\\
Femtosecond (\rev{Ti:sapphire}, Yb) & 0.8--1.03~$\mu$m & nonlinear (none at low intensity) & photodisruption; \rev{multiphoton} imaging\\
\bottomrule
\end{tabular}
\end{table}

The same mechanisms also define the hazards. For the eye, the most dangerous region is 400--1400~nm,
where the cornea and lens are transparent and the eye focuses a collimated beam on a retinal spot a
few tens of micrometres across: the irradiance on the retina can be some $10^5$ times that at the
pupil. Infrared light in this range is invisible and does not trigger the blink reflex. Beyond
1400~nm and in the ultraviolet the light is absorbed in the cornea and lens, which are the organs at
risk. Exposure limits are set accordingly~\cite{ICNIRP2013}; the green laser pointer, with its
possible leak of infrared light, is an example discussed in \LM{9}.

% ============================================================================
\section{Conclusions: the same story, in a living medium}
\label{sec:conclusions}
% ============================================================================

The companion essay showed that the optics of glass, water and air can be told with three
ingredients. Living matter needs no new ingredients, but it uses them differently.
\begin{itemize}
\item \emph{The sheet and its order} (\LM{2}). In glass, order on the scale of the wavelength
cancels the sideways light; in tissue, the absence of that order makes scattering the dominant
process, with $\mu_s'$ of tens of cm$^{-1}$. Where life needs transparency---the cornea, the
lens---it rebuilds just the order that is needed: not a crystal, but a uniform distribution on the
scale of the wavelength, a structure factor small at the wave vectors of light. \rev{Where it needs a
mirror, as in the light organ of the squid, it stacks the sheets at half a wavelength and makes the
backward wavelets add.}
\item \emph{The oscillator} (\rev{\LMs{1}{3}}). The chromophores are oscillators with large strengths and
broad bands; their resonances, with the $\lambda^{-4}$ and Mie scattering of the structures of the
cell, fix the optical window and the depth reached by each colour. The colours of blood, of skin, of
veins are read from their spectra as the blue of the sky was read from the Rayleigh cross section.
\item \emph{Self-consistency and time} (\rev{\LMs{4}{8}}). The collective response that slowed a pulse in
glass is replaced in tissue by a cascade of times: the femtosecond of absorption, the picoseconds of
internal conversion, the nanoseconds of fluorescence, the microseconds to seconds of triplet states,
and, on a larger scale, the times of heat diffusion and of sound. The pulse of a laser, compared with
these times, decides the mechanism.
\item \emph{The quantum} (\rev{\LMs{9}{10}}). Where the energy of a single photon matters---in the
breaking of DNA by ultraviolet light, in photoablation, in the excitation of a photosensitizer, in
vision---the classical oscillator gives the frequencies and the strengths, and quantum mechanics the
rule that a photon either has enough energy or does nothing.
\end{itemize}
\rev{The duration of the pulse plays a double role. Compared with the times of heat diffusion and of
sound, it decides whether the energy stays in the target; compared with the picoseconds the electrons
need to pass their energy to the molecules, it decides whether the energy becomes heat at all. Below
that limit the interaction is ``cold'': there is no time to thermalize.}

\rev{In tissue the same race is run again on a larger scale: multiple scattering spreads the light far
beyond the beam and over tens of picoseconds, and heat leaves a target in all three dimensions. Only
the ballistic light keeps the timing of an ultrashort pulse, and only a pulse shorter than the thermal
relaxation time keeps the heat where the light put it.}

Medicine has learnt to use all of this. Choosing the wavelength selects the target; choosing the
duration selects the mechanism; choosing the fluence selects the effect. A surgeon cutting with a
CO$_2$ laser, a dermatologist removing a tattoo, an ophthalmologist reshaping a cornea are, each in
their own way, applying the physics of oscillating dipoles to living matter\rev{ (Sec.~\ref{sec:applications})}.

\section*{\rev{Symbols and typical values}}
\addcontentsline{toc}{section}{\rev{Symbols and typical values}}
{\revon\footnotesize
\begin{longtable}{>{$}l<{$}>{\raggedright\arraybackslash}p{0.37\textwidth}>{\raggedright\arraybackslash}p{0.13\textwidth}>{\raggedright\arraybackslash}p{0.27\textwidth}}
\toprule
\text{Symbol} & Meaning & Unit & Typical value\\
\midrule
\endfirsthead
\toprule
\text{Symbol} & Meaning & Unit & Typical value\\
\midrule
\endhead
\multicolumn{4}{l}{\emph{Optics of tissue}}\\
n & refractive index & -- & 1.33 (water), 1.35--1.6 (tissue)\\
\lambda & wavelength (in vacuum) & nm & 193--10\,600 (medical lasers)\\
k=2\pi n/\lambda & wave number in the medium & nm$^{-1}$ & $\simeq0.02$ (visible)\\
\mathbf q & scattering vector, $q=2k\sin(\theta/2)$ & nm$^{-1}$ & $0$--$2k$\\
S(q) & structure factor & -- & 1 (random), $\simeq0.06$ (cornea)\\
\mu_a & absorption coefficient & cm$^{-1}$ & 0.1--1 (optical window); $\sim10^4$ (water, 2.94~$\mu$m)\\
\mu_s & scattering coefficient & cm$^{-1}$ & 100--1000\\
g & mean cosine of the scattering angle & -- & 0.8--0.95\\
\mu_s' & reduced scattering coefficient, $\mu_s(1-g)$ & cm$^{-1}$ & 10--50\\
\delta=1/\mu_{\rm eff} & optical penetration depth & mm & 0.1 (blue) to 10 (optical window)\\
\Phi & fluence rate & W/cm$^2$ & up to 3--5 times $I$ near the surface\\
R_s & reflectance of a surface & -- & 0.04--0.07 (skin)\\
\midrule
\multicolumn{4}{l}{\emph{Laser exposure}}\\
P & power & W & mW to 100~W\\
I & irradiance & W/cm$^2$ & $10^{-2}$--$10^{14}$\\
\tau & pulse duration, exposure time & s & $10^{-13}$--$10^{2}$\\
F=I\tau & fluence & J/cm$^2$ & 1--1000\\
h\nu & photon energy, $1240/\lambda$[nm] & eV & 0.12 (CO$_2$) to 6.4 (ArF)\\
\midrule
\multicolumn{4}{l}{\emph{Heat and pressure}}\\
\kappa & thermal diffusivity & m$^2$/s & $1.3\times10^{-7}$\\
\tau_{\rm th}=d^2/16\kappa & thermal relaxation time & s & ns (0.1~$\mu$m) to ms (100~$\mu$m)\\
\ell_{\rm th}=\sqrt{4\kappa\tau} & heat diffusion length in a time $\tau$ & m & 0.7~$\mu$m in 1~$\mu$s\\
c_s & speed of sound & m/s & 1500\\
\tau_s=d/c_s & acoustic confinement time & s & 0.7~ns for 1~$\mu$m\\
\Gamma & Gr\"uneisen coefficient & -- & 0.1--0.2\\
\Omega & Arrhenius damage integral & -- & 1 at the damage threshold\\
\midrule
\multicolumn{4}{l}{\emph{Electrons and plasma}}\\
E_F,\;T_F & Fermi energy and Fermi temperature (gold) & eV, K & 5.5~eV, 64\,000~K\\
\gamma_S & electron heat capacity constant, $C_e=\gamma_ST$ & J\,m$^{-3}$K$^{-2}$ & 66 (gold)\\
C_i & lattice heat capacity & J\,m$^{-3}$K$^{-1}$ & $2.5\times10^6$ (gold)\\
G & electron--phonon coupling constant & W\,m$^{-3}$K$^{-1}$ & $2\times10^{16}$ (gold)\\
\tau_{ei}=C_e/G & electron--lattice equilibration time & ps & $\simeq1$\\
h_{\rm K} & interface (Kapitza) conductance & W\,m$^{-2}$K$^{-1}$ & $10^8$ (gold/water)\\
n_e & free-electron density & cm$^{-3}$ & up to $10^{21}$--$10^{22}$\\
n_c & critical density, $1.1\times10^{21}/\lambda^2[\mu{\rm m}]$ & cm$^{-3}$ & $10^{19}$ (CO$_2$) to $3\times10^{22}$ (ArF)\\
\omega_p & plasma frequency & s$^{-1}$ & $=\omega$ at $n_c$\\
\nu & electron collision frequency & s$^{-1}$ & $\sim10^{15}$\\
n_2 & nonlinear (Kerr) index of water & cm$^2$/W & $\sim4\times10^{-16}$\\
\bottomrule
\end{longtable}
\par}

\section*{Data and codes}
\addcontentsline{toc}{section}{Data and codes}
\sloppy
The figures were computed with \rev{nine} Python scripts, \texttt{bio\_figures.py},
\texttt{bio\_cornea.py}, \rev{\texttt{bio\_fermi.py}, \texttt{bio\_cascade.py}, \texttt{bio\_nonthermal.py}, \texttt{bio\_np.py}, \texttt{bio\_plasma.py}, \texttt{bio\_ttm.py} and \texttt{bio\_mc.py}, which also produce Animations~3.1--3.3; scripts, data and animations are provided as ancillary files.} Optical constants of water: Segelstein's
compilation~\cite{Segelstein} as distributed by the \emph{refractiveindex.info} database (public
domain). Molar extinction of hemoglobin: compilation by S.~Prahl~\cite{Prahl}. Melanin and scattering
parameters: Ref.~\cite{Jacques2013}.

\section*{Acknowledgements}
The text, the calculations and the figures were developed with the assistance of an AI model
(Claude, Anthropic), used for drafting, coding and checking. \rev{The author, a laser physicist,
has verified the results within the limits of his competence, and in any case remains solely
responsible for the content.}


\begin{thebibliography}{99}
\bibitem{LM} G.~Reali, ``How light interacts with matter, revisited: a story told by oscillating dipoles and retarded fields'', \rev{arXiv:2611.10171} (2026).
\bibitem{AndersonParrish1981} R.R.~Anderson and J.A.~Parrish, ``The optics of human skin'', \emph{J.\ Invest.\ Dermatol.} \textbf{77}, 13--19 (1981).
\bibitem{AtchisonSmith} D.A.~Atchison and G.~Smith, \emph{Optics of the Human Eye} (Butterworth-Heinemann, Oxford, 2000).
\bibitem{Jacques2013} S.L.~Jacques, ``Optical properties of biological tissues: a review'', \emph{Phys.\ Med.\ Biol.} \textbf{58}, R37--R61 (2013).
\bibitem{Segelstein} D.J.~Segelstein, \emph{The Complex Refractive Index of Water}, M.S.\ thesis (University of Missouri--Kansas City, 1981).
\bibitem{HaleQuerry} G.M.~Hale and M.R.~Querry, ``Optical constants of water in the 200-nm to 200-$\mu$m wavelength region'', \emph{Appl.\ Opt.} \textbf{12}, 555--563 (1973).
\bibitem{Prahl} S.~Prahl, \emph{Optical absorption of hemoglobin} and \emph{Optical absorption of melanin}, Oregon Medical Laser Center, \texttt{omlc.org/spectra} (data of W.B.~Gratzer and N.~Kollias for hemoglobin).
\bibitem{WangWu} L.V.~Wang and H.-I.~Wu, \emph{Biomedical Optics: Principles and Imaging} (Wiley, Hoboken, NJ, 2007).
\bibitem{LeonardMeek1997} D.W.~Leonard and K.M.~Meek, ``Refractive indices of the collagen fibrils and extrafibrillar material of the corneal stroma'', \emph{Biophys.\ J.} \textbf{72}, 1382--1387 (1997).
\bibitem{Maurice1957} D.M.~Maurice, ``The structure and transparency of the cornea'', \emph{J.\ Physiol.} \textbf{136}, 263--286 (1957).
\bibitem{HartFarrell1969} R.W.~Hart and R.A.~Farrell, ``Light scattering in the cornea'', \emph{J.\ Opt.\ Soc.\ Am.} \textbf{59}, 766--774 (1969).
\bibitem{Benedek1971} G.B.~Benedek, ``Theory of transparency of the eye'', \emph{Appl.\ Opt.} \textbf{10}, 459--473 (1971).
\bibitem{MeekKnupp2015} K.M.~Meek and C.~Knupp, ``Corneal structure and transparency'', \emph{Prog.\ Retin.\ Eye Res.} \textbf{49}, 1--16 (2015).
\bibitem{DelayeTardieu1983} M.~Delaye and A.~Tardieu, ``Short-range order of crystallin proteins accounts for eye lens transparency'', \emph{Nature} \textbf{302}, 415--417 (1983).
\bibitem{Ash2017} C.~Ash, M.~Dubec, K.~Donne and T.~Bashford, ``Effect of wavelength and beam width on penetration in light--tissue interaction using computational methods'', \emph{Lasers Med.\ Sci.} \textbf{32}, 1909--1918 (2017).
\bibitem{Kienle1996} A.~Kienle, L.~Lilge, I.A.~Vitkin, M.S.~Patterson, B.C.~Wilson, R.~Hibst and R.~Steiner, ``Why do veins appear blue? A new look at an old question'', \emph{Appl.\ Opt.} \textbf{35}, 1151--1160 (1996).
\bibitem{Tsien1998} R.Y.~Tsien, ``The green fluorescent protein'', \emph{Annu.\ Rev.\ Biochem.} \textbf{67}, 509--544 (1998).
\bibitem{CIE} Commission Internationale de l'\'Eclairage, \emph{International Lighting Vocabulary}, CIE S~017 (Vienna, 2020).
\bibitem{SinhaHader2002} R.P.~Sinha and D.-P.~H\"ader, ``UV-induced DNA damage and repair: a review'', \emph{Photochem.\ Photobiol.\ Sci.} \textbf{1}, 225--236 (2002).
\bibitem{Holick2007} M.F.~Holick, ``Vitamin D deficiency'', \emph{N.\ Engl.\ J.\ Med.} \textbf{357}, 266--281 (2007).
\bibitem{MaiselsMcDonagh2008} M.J.~Maisels and A.F.~McDonagh, ``Phototherapy for neonatal jaundice'', \emph{N.\ Engl.\ J.\ Med.} \textbf{358}, 920--928 (2008).
\bibitem{NealsonHastings1979} \rev{K.H.~Nealson and J.W.~Hastings, ``Bacterial bioluminescence: its control and ecological significance'', \emph{Microbiol.\ Rev.} \textbf{43}, 496--518 (1979).}
\bibitem{JonesNishiguchi2004} \rev{B.W.~Jones and M.K.~Nishiguchi, ``Counterillumination in the Hawaiian bobtail squid, \emph{Euprymna scolopes} Berry (Mollusca: Cephalopoda)'', \emph{Mar.\ Biol.} \textbf{144}, 1151--1155 (2004).}
\bibitem{McFallNgaiMontgomery1990} \rev{M.J.~McFall-Ngai and M.K.~Montgomery, ``The anatomy and morphology of the adult bacterial light organ of \emph{Euprymna scolopes} Berry (Cephalopoda: Sepiolidae)'', \emph{Biol.\ Bull.} \textbf{179}, 332--339 (1990).}
\bibitem{MontgomeryMcFallNgai1998} \rev{M.K.~Montgomery and M.J.~McFall-Ngai, ``Late postembryonic development of the symbiotic light organ of \emph{Euprymna scolopes} (Cephalopoda: Sepiolidae)'', \emph{Biol.\ Bull.} \textbf{195}, 326--336 (1998).}
\bibitem{Crookes2004} \rev{W.J.~Crookes, L.-L.~Ding, Q.L.~Huang, J.R.~Kimbell, J.~Horwitz and M.J.~McFall-Ngai, ``Reflectins: the unusual proteins of squid reflective tissues'', \emph{Science} \textbf{303}, 235--238 (2004).}
\bibitem{Tong2009} \rev{D.~Tong, N.S.~Rozas, T.H.~Oakley, J.~Mitchell, N.J.~Colley and M.J.~McFall-Ngai, ``Evidence for light perception in a bioluminescent organ'', \emph{Proc.\ Natl.\ Acad.\ Sci.\ USA} \textbf{106}, 9836--9841 (2009).}
\bibitem{Nealson1970} \rev{K.H.~Nealson, T.~Platt and J.W.~Hastings, ``Cellular control of the synthesis and activity of the bacterial luminescent system'', \emph{J.\ Bacteriol.} \textbf{104}, 313--322 (1970).}
\bibitem{WatersBassler2005} \rev{C.M.~Waters and B.L.~Bassler, ``Quorum sensing: cell-to-cell communication in bacteria'', \emph{Annu.\ Rev.\ Cell Dev.\ Biol.} \textbf{21}, 319--346 (2005).}
\bibitem{BasslerTED} \rev{B.L.~Bassler, ``How bacteria `talk''', TED2009 (February 2009), \texttt{www.ted.com/talks/bonnie\_bassler\_how\_bacteria\_talk}; see also her TED2014 talk ``Quorum sensing: bacteria talks'', TED Archive, \texttt{www.youtube.com/watch?v=q2nWNZ-gixI}.}
\bibitem{Boulnois1986} J.-L.~Boulnois, ``Photophysical processes in recent medical laser developments: a review'', \emph{Lasers Med.\ Sci.} \textbf{1}, 47--66 (1986).
\bibitem{Niemz} M.H.~Niemz, \emph{Laser--Tissue Interactions: Fundamentals and Applications}, 4th ed.\ (Springer, Cham, 2019).
\bibitem{AndersonParrish1983} R.R.~Anderson and J.A.~Parrish, ``Selective photothermolysis: precise microsurgery by selective absorption of pulsed radiation'', \emph{Science} \textbf{220}, 524--527 (1983).
\bibitem{Dolmans2003} D.E.J.G.J.~Dolmans, D.~Fukumura and R.K.~Jain, ``Photodynamic therapy for cancer'', \emph{Nat.\ Rev.\ Cancer} \textbf{3}, 380--387 (2003).
\bibitem{Hamblin2017} M.R.~Hamblin, ``Mechanisms and applications of the anti-inflammatory effects of photobiomodulation'', \emph{AIMS Biophys.} \textbf{4}, 337--361 (2017).
\bibitem{Karu1999} T.~Karu, ``Primary and secondary mechanisms of action of visible to near-IR radiation on cells'', \emph{J.\ Photochem.\ Photobiol.\ B} \textbf{49}, 1--17 (1999).
\bibitem{Srinivasan1982} R.~Srinivasan and V.~Mayne-Banton, ``Self-developing photoetching of poly(ethylene terephthalate) films by far-ultraviolet excimer laser radiation'', \emph{Appl.\ Phys.\ Lett.} \textbf{41}, 576--578 (1982).
\bibitem{Trokel1983} S.L.~Trokel, R.~Srinivasan and B.~Braren, ``Excimer laser surgery of the cornea'', \emph{Am.\ J.\ Ophthalmol.} \textbf{96}, 710--715 (1983).
\bibitem{VogelVenugopalan2003} A.~Vogel and V.~Venugopalan, ``Mechanisms of pulsed laser ablation of biological tissues'', \emph{Chem.\ Rev.} \textbf{103}, 577--644 (2003).
\bibitem{Bell1880} A.G.~Bell, ``On the production and reproduction of sound by light'', \emph{Am.\ J.\ Sci.} \textbf{20}, 305--324 (1880).
\bibitem{WangHu2012} L.V.~Wang and S.~Hu, ``Photoacoustic tomography: in vivo imaging from organelles to organs'', \emph{Science} \textbf{335}, 1458--1462 (2012).
\bibitem{Vogel2005} A.~Vogel, J.~Noack, G.~H\"uttmann and G.~Paltauf, ``Mechanisms of femtosecond laser nanosurgery of cells and tissues'', \emph{Appl.\ Phys.\ B} \textbf{81}, 1015--1047 (2005).
\bibitem{Denk1990} W.~Denk, J.H.~Strickler and W.W.~Webb, ``Two-photon laser scanning fluorescence microscopy'', \emph{Science} \textbf{248}, 73--76 (1990).
\bibitem{Horton2013} \rev{N.G.~Horton, K.~Wang, D.~Kobat, C.G.~Clark, F.W.~Wise, C.B.~Schaffer and C.~Xu, ``\emph{In vivo} three-photon microscopy of subcortical structures within an intact mouse brain'', \emph{Nat.\ Photonics} \textbf{7}, 205--209 (2013).}
\bibitem{AshcroftMermin} \rev{N.W.~Ashcroft and N.D.~Mermin, \emph{Solid State Physics} (Holt, Rinehart and Winston, New York, 1976), Chaps.~2 and~26.}
\bibitem{LinZhigilei2008} \rev{Z.~Lin, L.V.~Zhigilei and V.~Celli, ``Electron-phonon coupling and electron heat capacity of metals under conditions of strong electron-phonon nonequilibrium'', \emph{Phys.\ Rev.\ B} \textbf{77}, 075133 (2008).}
\bibitem{Fann1992} \rev{W.S.~Fann, R.~Storz, H.W.K.~Tom and J.~Bokor, ``Electron thermalization in gold'', \emph{Phys.\ Rev.\ B} \textbf{46}, 13592--13595 (1992).}
\bibitem{Anisimov1974} \rev{S.I.~Anisimov, B.L.~Kapeliovich and T.L.~Perel'man, ``Electron emission from metal surfaces exposed to ultrashort laser pulses'', \emph{Sov.\ Phys.\ JETP} \textbf{39}, 375--377 (1974).}
\bibitem{Rethfeld2002} \rev{B.~Rethfeld, A.~Kaiser, M.~Vicanek and G.~Simon, ``Ultrafast dynamics of nonequilibrium electrons in metals under femtosecond laser irradiation'', \emph{Phys.\ Rev.\ B} \textbf{65}, 214303 (2002).}
\bibitem{Demtroder} \rev{W.~Demtr\"oder, \emph{Laser Spectroscopy 1: Basic Principles}, 5th ed.\ (Springer, Berlin, 2014).}
\bibitem{Hirsch2003} \rev{L.R.~Hirsch, R.J.~Stafford, J.A.~Bankson, S.R.~Sershen, B.~Rivera, R.E.~Price, J.D.~Hazle, N.J.~Halas and J.L.~West, ``Nanoshell-mediated near-infrared thermal therapy of tumors under magnetic resonance guidance'', \emph{Proc.\ Natl.\ Acad.\ Sci.\ USA} \textbf{100}, 13549--13554 (2003).}
\bibitem{Lapotko2009} \rev{D.~Lapotko, ``Plasmonic nanoparticle-generated photothermal bubbles and their biomedical applications'', \emph{Nanomedicine} \textbf{4}, 813--845 (2009).}
\bibitem{Plech2004} \rev{A.~Plech, V.~Kotaidis, S.~Gr\'esillon, C.~Dahmen and G.~von Plessen, ``Laser-induced heating and melting of gold nanoparticles studied by time-resolved x-ray scattering'', \emph{Phys.\ Rev.\ B} \textbf{70}, 195423 (2004).}
\bibitem{Ginzburg1964} \rev{V.L.~Ginzburg, \emph{The Propagation of Electromagnetic Waves in Plasmas} (Pergamon, Oxford, 1964).}
\bibitem{Kruer1988} \rev{W.L.~Kruer, \emph{The Physics of Laser Plasma Interactions} (Addison-Wesley, Redwood City, CA, 1988).}
\bibitem{Stuart1995} \rev{B.C.~Stuart, M.D.~Feit, A.M.~Rubenchik, B.W.~Shore and M.D.~Perry, ``Laser-induced damage in dielectrics with nanosecond to subpicosecond pulses'', \emph{Phys.\ Rev.\ Lett.} \textbf{74}, 2248--2251 (1995).}
\bibitem{Stuart1996} \rev{B.C.~Stuart, M.D.~Feit, S.~Herman, A.M.~Rubenchik, B.W.~Shore and M.D.~Perry, ``Nanosecond-to-femtosecond laser-induced breakdown in dielectrics'', \emph{Phys.\ Rev.\ B} \textbf{53}, 1749--1761 (1996).}
\bibitem{Chichkov1996} \rev{B.N.~Chichkov, C.~Momma, S.~Nolte, F.~von Alvensleben and A.~T\"unnermann, ``Femtosecond, picosecond and nanosecond laser ablation of solids'', \emph{Appl.\ Phys.\ A} \textbf{63}, 109--115 (1996).}
\bibitem{Ross1998} \rev{V.~Ross, G.~Naseef, G.~Lin, M.~Kelly, N.~Michaud, T.J.~Flotte, J.~Raythen and R.R.~Anderson, ``Comparison of responses of tattoos to picosecond and nanosecond Q-switched neodymium:YAG lasers'', \emph{Arch.\ Dermatol.} \textbf{134}, 167--171 (1998).}
\bibitem{Chiao1964} \rev{R.Y.~Chiao, C.H.~Townes and B.P.~Stoicheff, ``Stimulated Brillouin scattering and coherent generation of intense hypersonic waves'', \emph{Phys.\ Rev.\ Lett.} \textbf{12}, 592--595 (1964).}
\bibitem{Vogel1996} \rev{A.~Vogel, K.~Nahen, D.~Theisen and J.~Noack, ``Plasma formation in water by picosecond and nanosecond Nd:YAG laser pulses---Part I: Optical breakdown at threshold and superthreshold irradiance'', \emph{IEEE J.\ Sel.\ Top.\ Quantum Electron.} \textbf{2}, 847--860 (1996).}
\bibitem{Marburger1975} \rev{J.H.~Marburger, ``Self-focusing: theory'', \emph{Prog.\ Quantum Electron.} \textbf{4}, 35--110 (1975).}
\bibitem{Vogel1990} \rev{A.~Vogel, P.~Schweiger, A.~Frieser, M.N.~Asiyo and R.~Birngruber, ``Intraocular Nd:YAG laser surgery: laser-tissue interaction, damage range, and reduction of collateral effects'', \emph{IEEE J.\ Quantum Electron.} \textbf{26}, 2240--2260 (1990).}
\bibitem{Wei2019} \rev{C.H.~Wei, Q.Y.~Dai, L.X.~Mei, Y.~Ge, P.F.~Zhang and E.~Song, ``Paired eye-control study of unilateral opaque bubble layer in femtosecond laser assisted laser in situ keratomileusis'', \emph{Int.\ J.\ Ophthalmol.} \textbf{12}, 654--659 (2019).}
\bibitem{Tan1989} \rev{O.T.~Tan, K.~Sherwood and B.A.~Gilchrest, ``Treatment of children with port-wine stains using the flashlamp-pulsed tunable dye laser'', \emph{N.\ Engl.\ J.\ Med.} \textbf{320}, 416--421 (1989).}
\bibitem{Grossman1996} \rev{M.C.~Grossman, C.~Dierickx, W.~Farinelli, T.~Flotte and R.R.~Anderson, ``Damage to hair follicles by normal-mode ruby laser pulses'', \emph{J.\ Am.\ Acad.\ Dermatol.} \textbf{35}, 889--894 (1996).}
\bibitem{Altshuler2001} \rev{G.B.~Altshuler, R.R.~Anderson, D.~Manstein, H.H.~Zenzie and M.Z.~Smirnov, ``Extended theory of selective photothermolysis'', \emph{Lasers Surg.\ Med.} \textbf{29}, 416--432 (2001).}
\bibitem{Manstein2004} \rev{D.~Manstein, G.S.~Herron, R.K.~Sink, H.~Tanner and R.R.~Anderson, ``Fractional photothermolysis: a new concept for cutaneous remodeling using microscopic patterns of thermal injury'', \emph{Lasers Surg.\ Med.} \textbf{34}, 426--438 (2004).}
\bibitem{Bernstein2006} \rev{E.F.~Bernstein, ``Laser treatment of tattoos'', \emph{Clin.\ Dermatol.} \textbf{24}, 43--55 (2006).}
\bibitem{Kossida2012} \rev{T.~Kossida, D.~Rigopoulos, A.~Katsambas and R.R.~Anderson, ``Optimal tattoo removal in a single laser session based on the method of repeated exposures'', \emph{J.\ Am.\ Acad.\ Dermatol.} \textbf{66}, 271--277 (2012).}
\bibitem{Anderson1993} \rev{R.R.~Anderson, R.~Geronemus, S.L.~Kilmer, W.~Farinelli and R.E.~Fitzpatrick, ``Cosmetic tattoo ink darkening: a complication of Q-switched and pulsed-laser treatment'', \emph{Arch.\ Dermatol.} \textbf{129}, 1010--1014 (1993).}
\bibitem{DRS1981} \rev{Diabetic Retinopathy Study Research Group, ``Photocoagulation treatment of proliferative diabetic retinopathy: clinical application of Diabetic Retinopathy Study (DRS) findings, DRS report number 8'', \emph{Ophthalmology} \textbf{88}, 583--600 (1981).}
\bibitem{Sekundo2011} \rev{W.~Sekundo, K.S.~Kunert and M.~Blum, ``Small incision corneal refractive surgery using the small incision lenticule extraction (SMILE) procedure for the correction of myopia and myopic astigmatism: results of a 6 month prospective study'', \emph{Br.\ J.\ Ophthalmol.} \textbf{95}, 335--339 (2011).}
\bibitem{Nagy2009} \rev{Z.~Nagy, A.~Takacs, T.~Filkorn and M.~Sarayba, ``Initial clinical evaluation of an intraocular femtosecond laser in cataract surgery'', \emph{J.\ Refract.\ Surg.} \textbf{25}, 1053--1060 (2009).}
\bibitem{AronRosa1980} \rev{D.~Aron-Rosa, J.J.~Aron, M.~Griesemann and R.~Thyzel, ``Use of the neodymium-YAG laser to open the posterior capsule after lens implant surgery: a preliminary report'', \emph{J.\ Am.\ Intraocul.\ Implant Soc.} \textbf{6}, 352--354 (1980).}
\bibitem{Latina1995} \rev{M.A.~Latina and C.~Park, ``Selective targeting of trabecular meshwork cells: in vitro studies of pulsed and CW laser interactions'', \emph{Exp.\ Eye Res.} \textbf{60}, 359--371 (1995).}
\bibitem{TAP1999} \rev{Treatment of Age-Related Macular Degeneration with Photodynamic Therapy (TAP) Study Group, ``Photodynamic therapy of subfoveal choroidal neovascularization in age-related macular degeneration with verteporfin: one-year results of 2 randomized clinical trials---TAP report 1'', \emph{Arch.\ Ophthalmol.} \textbf{117}, 1329--1345 (1999).}
\bibitem{StrongJako1972} \rev{M.S.~Strong and G.J.~Jako, ``Laser surgery in the larynx: early clinical experience with continuous CO$_2$ laser'', \emph{Ann.\ Otol.\ Rhinol.\ Laryngol.} \textbf{81}, 791--798 (1972).}
\bibitem{Chan1999} \rev{K.F.~Chan, G.J.~Vassar, T.J.~Pfefer, J.M.H.~Teichman, R.D.~Glickman, S.T.~Weintraub and A.J.~Welch, ``Holmium:YAG laser lithotripsy: a dominant photothermal ablative mechanism with chemical decomposition of urinary calculi'', \emph{Lasers Surg.\ Med.} \textbf{25}, 22--37 (1999).}
\bibitem{FraundorferGilling1998} \rev{M.R.~Fraundorfer and P.J.~Gilling, ``Holmium:YAG laser enucleation of the prostate combined with mechanical morcellation: preliminary results'', \emph{Eur.\ Urol.} \textbf{33}, 69--72 (1998).}
\bibitem{Malek1998} \rev{R.S.~Malek, D.M.~Barrett and R.S.~Kuntzman, ``High-power potassium-titanyl-phosphate (KTP/532) laser vaporization prostatectomy: 24 hours later'', \emph{Urology} \textbf{51}, 254--256 (1998).}
\bibitem{Navarro2001} \rev{L.~Navarro, R.J.~Min and C.~Bon\'e, ``Endovenous laser: a new minimally invasive method of treatment for varicose veins---preliminary observations using an 810~nm diode laser'', \emph{Dermatol.\ Surg.} \textbf{27}, 117--122 (2001).}
\bibitem{KellerHibst1989} \rev{U.~Keller and R.~Hibst, ``Experimental studies of the application of the Er:YAG laser on dental hard substances: II. Light microscopic and SEM investigations'', \emph{Lasers Surg.\ Med.} \textbf{9}, 345--351 (1989).}
\bibitem{Stummer2006} \rev{W.~Stummer, U.~Pichlmeier, T.~Meinel, O.D.~Wiestler, F.~Zanella and H.-J.~Reulen, ``Fluorescence-guided surgery with 5-aminolevulinic acid for resection of malignant glioma: a randomised controlled multicentre phase III trial'', \emph{Lancet Oncol.} \textbf{7}, 392--401 (2006).}
\bibitem{SeveringhausHonda1987} \rev{J.W.~Severinghaus and Y.~Honda, ``History of blood gas analysis. VII. Pulse oximetry'', \emph{J.\ Clin.\ Monit.} \textbf{3}, 135--138 (1987).}
\bibitem{Jobsis1977} \rev{F.F.~J\"obsis, ``Noninvasive, infrared monitoring of cerebral and myocardial oxygen sufficiency and circulatory parameters'', \emph{Science} \textbf{198}, 1264--1267 (1977).}
\bibitem{Huang1991} \rev{D.~Huang, E.A.~Swanson, C.P.~Lin, J.S.~Schuman, W.G.~Stinson, W.~Chang, M.R.~Hee, T.~Flotte, K.~Gregory, C.A.~Puliafito and J.G.~Fujimoto, ``Optical coherence tomography'', \emph{Science} \textbf{254}, 1178--1181 (1991).}
\bibitem{ICNIRP2013} International Commission on Non-Ionizing Radiation Protection, ``ICNIRP guidelines on limits of exposure to laser radiation of wavelengths between 180~nm and 1,000~$\mu$m'', \emph{Health Phys.} \textbf{105}, 271--295 (2013).
\end{thebibliography}
\end{document}